\documentclass[aps,physrev,reprint,superscriptaddress,amsmath,amssymb,
               longbibliography,nofootinbib]{revtex4-2}
\usepackage[T1]{fontenc}
\usepackage[english]{babel}
\babelprovide[import=en]{en} 
\addto\captionsenglish{}
\usepackage{mathtools,amsthm}
\usepackage{microtype,xcolor,graphicx}
\usepackage{tikz,needspace,placeins}
\IfFileExists{sourcesans.sty}
  {\usepackage[scale=.94]{sourcesans}}
  {\IfFileExists{sourcesanspro.sty}{\usepackage[scale=.94]{sourcesanspro}}{}}
\usepackage[colorlinks=true,linkcolor=teal!55!black,citecolor=teal!55!black,urlcolor=teal!55!black]{hyperref}
\hypersetup{pdftitle={The Tails Matter: Thermal Phase Transitions in Quantum Spin Chains with fast-decaying interactions},
            pdfauthor={Ángela Capel, Álvaro M. Alhambra, David Pérez-García}}
\graphicspath{{figures/}}
\definecolor{proofteal}{HTML}{076964}
\definecolor{proofblue}{HTML}{355781}
\definecolor{proofgray}{HTML}{64717B}

\newcommand{\one}{\mathbf1}
\newcommand{\ee}{\mathrm e}
\newcommand{\Tr}{\operatorname{Tr}}
\newcommand{\Cov}{\operatorname{Cov}}
\newcommand{\MC}{\mathcal M}
\newtheorem{proposition}{Proposition}[section]
\newtheorem{lemma}[proposition]{Lemma}
\newtheorem{appendixtheorem}[proposition]{Theorem}
\theoremstyle{remark}
\newtheorem*{remark}{Remark}
\definecolor{figureteal}{HTML}{086F72}
\definecolor{figureblue}{HTML}{385B89}
\newtheoremstyle{resultsummary}{0pt}{0pt}{\normalfont}{}{\color{statementaccent}\sffamily\bfseries}{.}{.5em}{}
\theoremstyle{resultsummary}
\newtheorem{introresult}{Main result}
\newtheorem*{definition}{Definition}

\newtheoremstyle{formalresult}{0pt}{0pt}{\normalfont}{}{\color{statementaccent}\sffamily\bfseries}{.}{\newline}{}
\theoremstyle{formalresult}
\newtheorem{mainresult}{Main result}
\theoremstyle{plain}
\definecolor{statementgreen}{HTML}{729180}
\newsavebox{\statementbox}
\newenvironment{statementframe}[1][statementgreen]
 {\par\addvspace{8pt}\colorlet{statementaccent}{#1}\begin{lrbox}{\statementbox}%
  \begin{minipage}{\dimexpr\linewidth-14.7pt\relax}}
 {\end{minipage}\end{lrbox}%
  \begingroup\setlength{\parindent}{0pt}\setlength{\fboxsep}{0pt}\setlength{\fboxrule}{.35pt}%
  \fcolorbox{statementaccent!55}{statementaccent!6}{%
    {\color{statementaccent}\vrule width 1.6pt height \dimexpr\ht\statementbox+3pt\relax
      depth \dimexpr\dp\statementbox+3pt\relax}%
    \kern5.4pt\usebox{\statementbox}\kern7pt}%
  \par\endgroup\addvspace{8pt}}
\AddToHook{env/introresult/before}{\begin{statementframe}[figureteal]}
\AddToHook{env/introresult/after}{\end{statementframe}}
\AddToHook{env/mainresult/before}{\begin{statementframe}[figureteal]}
\AddToHook{env/mainresult/after}{\end{statementframe}}
\AddToHook{env/definition/before}{\begin{statementframe}[figureblue]}
\AddToHook{env/definition/after}{\end{statementframe}}
\AddToHook{env/theorem/before}{\begin{statementframe}[figureblue]\raggedright
  \setlength{\abovedisplayskip}{2.5pt}\setlength{\belowdisplayskip}{2.5pt}%
  \setlength{\abovedisplayshortskip}{2pt}\setlength{\belowdisplayshortskip}{2pt}}
\AddToHook{env/theorem/after}{\end{statementframe}}
\AddToHook{env/appendixtheorem/before}{\begin{statementframe}}
\AddToHook{env/appendixtheorem/after}{\end{statementframe}}
\AddToHook{env/lemma/before}{\begin{statementframe}}
\AddToHook{env/lemma/after}{\end{statementframe}}
\AddToHook{env/proposition/before}{\begin{statementframe}}
\AddToHook{env/proposition/after}{\end{statementframe}}

\AddToHook{env/thebibliography/begin}{\interlinepenalty=10000}
\begin{document}

\title{The Tails Matter: Thermal Phase Transitions in Quantum Spin Chains
with~Fast-Decaying~Interactions}
\author{Ángela Capel}
\email{ac2722@cam.ac.uk}
\affiliation{Department of Applied Mathematics and Theoretical Physics, University of Cambridge, Cambridge CB3~0WA, United Kingdom}
\affiliation{Fachbereich Mathematik, Universität Tübingen, 72076 Tübingen, Germany}
\author{Álvaro M. Alhambra}
\email{alvaro.alhambra@csic.es}
\affiliation{Instituto de Física Teórica UAM/CSIC, C.~Nicolás Cabrera 13--15, Cantoblanco, 28049 Madrid, Spain}
\affiliation{Quantum Advanced Research Center (QuARC), CSIC, C.~Nicolás Cabrera 13--15, Cantoblanco, 28049 Madrid, Spain}
\author{David Pérez-García}
\email{dperezga@ucm.es}
\affiliation{Departamento de Análisis Matemático y Matemática Aplicada, Universidad Complutense de Madrid, 28040 Madrid, Spain}
\affiliation{Instituto de Ciencias Matemáticas (ICMAT), 28049 Madrid, Spain}

\begin{abstract}
We show that a one-dimensional quantum spin chain with rapidly decaying interactions can undergo a thermal phase transition even when its Gibbs state is unique, its free-energy density is analytic and its correlations decay rapidly at every positive temperature. The transition is instead quantified by how much local expectation values are affected by conditioning on distant  measurement outcomes, which we identify as the breakdown of the local topological quantum order (LTQO) condition for thermal states.  For every \(0<\gamma<1\), we construct a 2-body translation-invariant Hamiltonian with interactions decaying as \(\mathrm{e}^{-s^\gamma}\) for which LTQO breaks down below a constant temperature. This means that, in this regime, conditioning on a particular spin pattern makes an exponentially unlikely outcome almost certain at arbitrarily large distances, something impossible for classical one-dimensional Gibbs measures with the same interaction decay.
We show that for translation-invariant spin chains with exponentially-decaying two-body interactions, LTQO  holds at every positive temperature. At the same time, we also show that LTQO still holds at high temperatures, including all models with stretched-exponentially-decaying interactions.
Our results thus reveal a qualitative distinction between exponential and sub-exponential long-range interactions exclusive to quantum Hamiltonians that is invisible to ordinary decay of correlations. 
\end{abstract}
\maketitle

\section{Introduction}

It is well known that short-range quantum spin chains do not exhibit thermal phase transitions in the usual thermodynamic sense. This was initially formalized in Araki's seminal work~\cite{Araki}, in which he proved that translation-invariant quantum chains with finite-range interactions have analytic free-energy density and exponentially-decaying correlations at every positive temperature. Araki's result has been extended in several directions. In~\cite{BCPH} it was proved that, in the same setting, the mutual information between two intervals also decays exponentially with their distance. In~\cite{PPH}, exponential decay of correlations was extended to exponentially-decaying interactions at sufficiently high temperature. Later, \cite{KK} proved that for interactions decaying as a stretched exponential $\ee^{-s^\gamma}$, correlations obey another stretched-exponential bound at every positive temperature, and superpolynomially-decaying interactions also yield superpolynomially-decaying correlations at every positive temperature. More recently,~\cite{LongRange} showed that the free-energy density is analytic at every positive temperature for translation-invariant interactions falling off at least as $s^{-\alpha}$ with $\alpha>2$.

This body of work completely rules out the appearance of standard thermodynamic phase transitions in
translation-invariant quantum spin chains, as expected since the solution of the 1D Ising model. 
At the same time, we learnt from the appearance of topological order that there could be phase transitions that are invisible to the usual qualifiers (such as decay of correlations or analyticity of the free energy) that nevertheless may have a specific measurable effect. In this work, we show that this is the case if one considers the joint statistics of distant measurements in thermal quantum spin chains. 

We focus on translation-invariant 1D Hamiltonians with two-body interactions of the form 
\begin{equation}\label{eq:hamilt}
  H_V\coloneqq\sum_{\substack{s\ge1\\ i,i+s\in V}}h_{i,i+s},
\end{equation}
where the interaction stength $J_s\coloneqq\|h_{i,i+s}\|$ is independent of $i$ by translation invariance and $s$ is the distance in the chain.

The quantity that detects the phase transition is the {\it Local Topological Quantum Order} (LTQO) property~\cite{MZ,Cirac}, which measures how fixing measurement outcomes at a certain region (e.g. a boundary) can affect a distant region (e.g. the bulk). The {\it LTQO decay} then quantifies the speed at which boundary changes disappear in the bulk in the thermal state $\ee^{-\beta H_V}/Z_\beta^V$, as a function of the distance to the boundary. If the LTQO decay changes its qualitative behavior between low and high temperatures, we say that the system is experiencing an \textit{LTQO thermal phase transition}. First, we show that the  LTQO decay admits an upper bound of the same qualitative
form as the decay of the interaction strength $J_s$ in a wide range of settings. 

\begin{introresult}[informal]\label{res:intro-exponential}
If the interaction strength decays exponentially, there are no LTQO thermal phase transitions. The LTQO decay is exponential at every positive temperature.
\end{introresult}

\begin{introresult}[informal]\label{res:intro-high-temperature}
If the interaction strength decays as a stretched exponential, then there exists a temperature $T_{\rm high}$, depending on the interaction bounds and the local dimension but independent of the system size, above which the LTQO decay also obeys a stretched-exponential bound.
\end{introresult}
Instead, beyond the regime covered by these results, we have the following.
\begin{introresult}[informal]\label{res:intro-transition}
We construct an explicit Hamiltonian where the interaction strength decays as a stretched exponential and such that, below a positive temperature $T_{\rm low}$ independent of the system size, the LTQO decay is $\Omega(1)$, i.e. there is no decay at all. Combined with Result~\ref{res:intro-high-temperature}, this shows that \textbf{the Hamiltonian experiences an LTQO thermal phase transition}.
\end{introresult}

For this Hamiltonian, the usual correlation functions in the thermal state obey a stretched-exponential bound~\cite{KK}, and the free-energy density is analytic at every positive temperature~\cite{LongRange}. This result is a purely quantum effect: if one considers the classical analogue of LTQO, which is the notion of \emph{weak spatial mixing} \cite{dobrushin_completely_1987}, then for classical one-dimensional chains with long-range interactions of strength $O(s^{-\alpha})$ for some $\alpha >2$, the influence of a fixed boundary configuration decays at every positive temperature~\cite{Dobrushin74} and for classical interactions decaying as a stretched exponential, such influence decays as a stretched exponential too. The construction thus severely obstructs the equivalence of the Dobrushin-Shlosman conditions in quantum systems \cite{dobrushin_completely_1987}.  One can potentially trace the origin of this effect to the breakdown of the complex-time effective light-cone of local observables, as observed in \cite{LongRange}, which does not exist in classical Hamiltonians.

\begin{figure*}[!t]
\centering
\includegraphics[width=.78\linewidth]{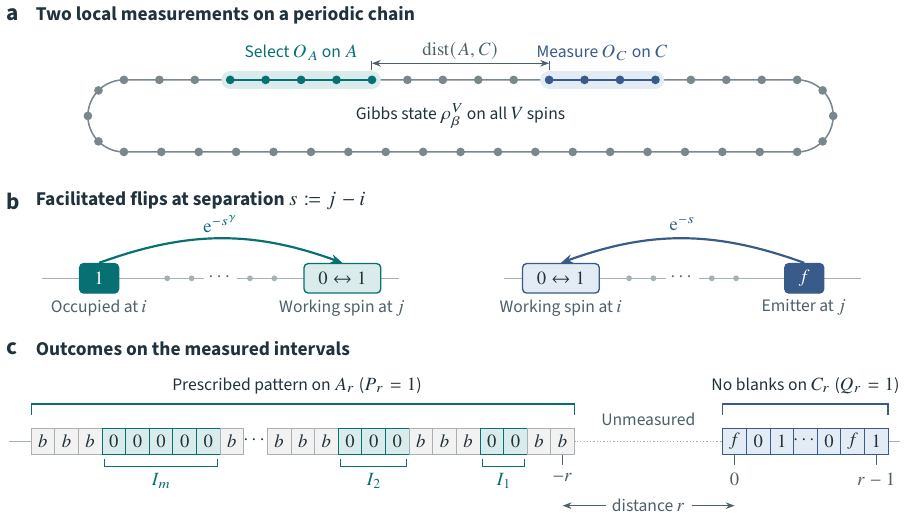}
\caption{\textbf{Two measurements on a spin chain.}
\textbf{a,} The periodic chain illustrates the supports of $O_A$ and $O_C$. The Gibbs state
$\rho_\beta^V$ describes all spins and the arrow marks the separation $r$.
\textbf{b,} An occupied spin ($1$) enables a flip to its right. An emitter ($f$) enables a flip to its left.
\textbf{c,} On $A_r$, the projector $P_r$ specifies intervals of empty spins ($0$) separated by blanks ($b$).
On $C_r$, $Q_r$ accepts any sequence without a blank.}
\label{fig:geometry}
\end{figure*}


\subsection{Local Topological Quantum Order}

A key feature of most definitions of \emph{topological order} is the fact that different ground states are locally indistinguishable in contractible regions, as recognized in the formal definition of topological quantum order by Bravyi, Hastings and Michalakis~\cite{BHM}. A quantitative version of this notion was introduced by Michalakis and Zwolak~\cite{MZ} under the name {\it Local Topological Quantum Order (LTQO)}, where it was shown, together with a local gap condition, to guarantee the stability of the spectral gap for frustration-free Hamiltonians. Since then, this condition has played an important role in the study of topological quantum phases of matter. 

In~\cite{Cirac}, LTQO was related to a condition expressed purely in terms of a given state, without requiring an underlying
Hamiltonian. We here identify this notion as a relevant one in the thermal setting, and use it to study how a change in boundary conditions affects observables in the distant bulk.

For a Hamiltonian of the form~\eqref{eq:hamilt} on a finite chain $V$, the Gibbs density matrix at inverse temperature $\beta=1/T$ is
\[
 \rho_\beta^V\coloneqq\frac{\ee^{-\beta H_V}}{Z_\beta^V},\qquad Z_\beta^V\coloneqq\Tr\ee^{-\beta H_V}.
\]
For a local observable $O$ supported in $V$, its expectation is $\omega_\beta^V(O)\coloneqq\Tr(\rho_\beta^V O)$. The infinite-volume Gibbs state is defined on local observables by
\[
 \omega_\beta(O)\coloneqq\lim_{V\uparrow\mathbb Z}\omega_\beta^V(O).
\]
This limit exists at every $T>0$ for the interactions considered here, which have finite energy across a cut and hence a unique Gibbs state~\cite{uniqueness,PPH}.

Consider a region of interest $R$ in the chain and define $A$ as the complementary region, seen as the boundary of $R$. Take an operator $O_A\ge 0$, whose action on $\omega_\beta$ can be interpreted as selecting a particular boundary condition. Here we take $A$ to be a finite interval and assume $\omega_\beta(O_A)>0$. Define the resulting state, conditioned on the boundary condition $O_A$, as the normalized state $\omega_\beta(\cdot | O_A)$ on $R$. In finite volume, its unnormalized density matrix on $V\setminus A$ is $\operatorname{tr}_A(O_A\rho_\beta^V)$. That is, for a local observable $O_R$ on $R$,
\[
 \omega_\beta(O_R | O_A)\coloneqq\frac{\omega_\beta(O_R\otimes O_A)}{\omega_\beta(O_A)}.
\]

 Let us measure an observable $O_C$ on a finite interval $C\subseteq R$ and compare its mean over all repetitions with its mean over those in which a selected outcome $O_A$ on $A$ occurred (Fig.~\ref{fig:geometry}a). The LTQO property holds if, for every such outcome, however unlikely, the difference between both means becomes negligible as the distance $r$ from $A$ to $C$ increases, i.e.
\begin{equation}\label{eq:LTQO-1}
\left|\omega_\beta(O_C | O_A)-\omega_\beta(O_C)\right|\le \lambda_\beta(r)\|O_C\|,
\end{equation}
where $r\coloneqq d(A,C)$ and $\lambda_\beta(r)$ is a rapidly decaying function independent of the lengths of $A$ and $C$. 

\begin{definition}[LTQO decay]
The {\it LTQO decay} of $\omega_\beta$ is the optimal bound in~\eqref{eq:LTQO-1} over intervals at distance at~least~$r$,
\begin{equation}\label{def:ltqo-decay}
 \lambda_\beta(r)\coloneqq\sup_{\substack{d(A,C)\ge r,\;O_A\ge0\\\omega_\beta(O_A)>0\\\|O_C\|\le1}}
  |\omega_\beta(O_C\vert O_A)-\omega_\beta(O_C)|,
\end{equation}
where $A$ and $C$ range over finite intervals.
\end{definition}
Note that Eq.~\eqref{eq:LTQO-1} can be rewritten as
\begin{multline}\label{eq:LTQO-2}
\left|\omega_\beta(O_A \otimes O_C)-\omega_\beta(O_A)\omega_\beta(O_C)\right|\\
\le \lambda_\beta(r)\|O_C\|\,\omega_\beta(O_A).
\end{multline}
This highlights that LTQO can be seen as a stronger type of decay of correlations in which $O_A$ enters the right-hand side via its expectation value instead of with the norm $\|O_A\|$. This differs from ordinary covariance bounds~\cite{CLP}, for which we instead have
\begin{multline}\label{eq:covariance}
\left|\omega_\beta(O_A \otimes O_C)-\omega_\beta(O_A)\omega_\beta(O_C)\right|\\
\le f_\beta(r)\|O_C\|\, \|O_A\|\,,
\end{multline}
where we can simply define $f_\beta(r)$ as the smallest function for which this inequality holds for all $O_A,O_C$ on
finite intervals at distance at least $r$. 
Such covariance bounds have been used to establish locality and stability of thermal expectations~\cite{Kliesch,CapelLocality,Trivedi,Mobus}.

From Eq.~\eqref{eq:LTQO-2}, it is also natural to consider a more symmetric bound in which both observables enter through their expectations. For $O_A,O_C\ge0$, this takes the form
\begin{multline}\label{eq:mixing-1}
\left|\omega_\beta(O_A \otimes O_C)-\omega_\beta(O_A)\omega_\beta(O_C)\right|\\
\le \MC_\beta(r)\,\omega_\beta(O_A)\omega_\beta(O_C).
\end{multline}
This bound follows from the stronger {\it mixing condition}~\cite{BCPH,Strong} on the reduced states for regions $A$, $C$ and their union. The {\it mixing condition decay} is defined as
\begin{equation}
\MC_\beta(r)\coloneqq\sup_{d(A,C)\ge r}
  \big\|\rho_{AC}(\rho_A\otimes \rho_C)^{-1}-\one_{AC}\big\|,
 \label{eq:mixing-cond}
\end{equation}
where the operator norm appearing in the expression is called {\it mixing norm}, both regions $A$ and $C$ are intervals and $\rho_A$, $\rho_C$, $\rho_{AC}$ are the reduced density matrices of $\omega_\beta$. Note that, as shown in Section~\ref{sec:interior-ltqo} we have that 
\begin{equation}\label{eq:sepcorr}
f_\beta(r) \le  \lambda_\beta(r)\le \mathcal{M}_\beta(r).
\end{equation}
The mixing condition has previously been used to estimate the mixing time of dissipative dynamics modelling thermal noise~\cite{BardetPRL,Bardet,CPS}.

For the classical one-dimensional chains considered
above, these notions of mixing are closely related \cite{Dobrushin74,dobrushin_completely_1987}. However, in the quantum setting, the breakdown of LTQO implies that these quantities can scale very differently, as we show below.

\section{Main results}

We now state Main results~\ref{res:intro-exponential}--\ref{res:intro-transition} precisely and sketch their proofs. Appendix~\ref{app:upper} proves the upper bounds in Section~\ref{sec:upper-bounds}, and Appendix~\ref{app:witness} proves the low-temperature result in Section~\ref{sec:low-temperature}.

\subsection{Upper bounds on mixing and LTQO}\label{sec:upper-bounds}

As we have seen in Eq.~\eqref{eq:sepcorr}, to bound the LTQO decay $\lambda_\beta(r)$ it suffices to bound the mixing condition decay $\MC_\beta(r)$. The bounds we obtain are independent of the lengths of the intervals $A$ and $C$. We first consider the case in which the interaction strength $J_s$ decays exponentially.

\begin{mainresult}[Exponential interactions]\label{thm:exp}
Consider a translation-invariant Hamiltonian of the form~\eqref{eq:hamilt} with finite local dimension and $J_s\le J\ee^{-as}$ for some $J,a>0$. At each inverse temperature $\beta\coloneqq 1/T>0$, there are constants $C_\beta,c_\beta>0$ such that, for all $r\ge1$,
\[
 \lambda_\beta(r)\le\MC_\beta(r)\le C_\beta\ee^{-c_\beta r}.
\]
\end{mainresult}

In particular, these Hamiltonians cannot undergo an LTQO thermal phase transition. If the interaction strength decays as a stretched exponential, we can still show that both LTQO and the mixing condition hold at sufficiently high temperature. In this case, we do not need to assume translation invariance.

\begin{mainresult}[Stretched-exponential interactions]\label{thm:stretch}
Consider a Hamiltonian of the form~\eqref{eq:hamilt}, not necessarily translational invariant, with finite local dimension and $\|h_{i,i+s}\|\le J\ee^{-as^\gamma}$ uniformly in $i$, where $J,a>0$ and $0<\gamma<1$. There is a finite threshold $T_{\rm high}$ independent of the system size. For each $T>T_{\rm high}$ there are constants $K_\beta,k_\beta>0$ such that, for all $r\ge1$,
\[
 \lambda_\beta(r)\le\MC_\beta(r)
 \le K_\beta\exp[-k_\beta r^{\gamma/(1+\gamma)}].
\]
\end{mainresult}

Let us sketch here the proofs of these results, which we prove in full in Appendix~\ref{app:upper}. They both proceed along very similar lines. In both cases, we start with a finite chain $ABC$, where $B$ is the interval between $A$ and $C$, and deduce the mixing condition between $A$ and $C$ from the decay of correlations between them. To simplify the notation in both proofs, we fix $\beta >0$ and suppress the dependence on $\beta$ of the Gibbs states, partition functions and expansionals hereafter.

Let $H_X$ be the Hamiltonian restricted to $X$. For adjacent intervals $X,Y$, let $E_{X,Y}\coloneqq\ee^{-\beta H_{XY}}\ee^{\beta(H_X+H_Y)}$ denote Araki's expansional~\cite{Araki,BCPH}. We can then write
\[
 \ee^{-\beta H_{ABC}}
 =\ee^{-\beta(H_A+H_B+H_C)}E_{A,B}^\dagger E_{AB,C}^\dagger .
\]
Let $\rho^X\coloneqq\ee^{-\beta H_X}/Z_X$ be the Gibbs state on $X$ and $\mathbb E_B(O)\coloneqq\operatorname{tr}_B(\rho^B O)$ the partial Gibbs average of $O$ over $B$. Tracing out $B$ in the global Gibbs state $\rho^{ABC}$, we obtain
\begin{equation}\label{eq:gibbsAC}
     \rho_{AC}:= \operatorname{tr}_B(\rho^{ABC})\propto(\rho^A\otimes\rho^C)\,
 \mathbb E_B(E_{A,B}^\dagger E_{AB,C}^\dagger).
\end{equation}
If this average factorized over $A$ and $C$, we would have $\rho_{AC}=\rho_A\otimes\rho_C$. The goal is to show that this is approximately true in the sense of \eqref{eq:mixing-cond}.

Next, write $B=B_1B_2B_3$, with $|B_1|=|B_3|=\ell\coloneqq\lfloor |B|/3\rfloor$ (Fig.~\ref{fig:buffer-splitting}). We first localize the two expansionals near the ends of $B$, obtaining $E_{A,B_1}^\dagger$ and $E_{B_3,C}^\dagger$. Since $|B_2|\ge\ell$, decay of correlations in $\rho^B$ then controls the error in averaging them separately.

Let us first prove Main result~\ref{thm:exp}. In Lemma~\ref{lem:boundary} of Appendix~\ref{app:upper}, we use the complex-time estimates of~\cite[Thm.~1]{LongRange} to localize the two expansionals of \eqref{eq:gibbsAC} to $AB_1$ and $B_3C$ at every positive temperature. Applying the lemma at both ends of $B$ gives
\begin{equation}\label{eq:sketch-localization}
 \big\|E_{A,B}^\dagger E_{AB,C}^\dagger
       -E_{A,B_1}^\dagger E_{B_3,C}^\dagger\big\|
 \le K_1\ee^{-\frac{a}{2}\ell}.
\end{equation}
Here $K_1>0$ is independent of the interval lengths. The two localized factors have supports separated by at least $\ell$ sites. For translation-invariant, exponentially-decaying interactions, correlations in $\rho^B$ decay exponentially~\cite[Thm.~7]{LongRange}. Lemma~\ref{lem:two-cut-cov} in Appendix~\ref{app:upper} applies this estimate to matrix elements of the localized expansionals and yields
\begin{multline}\label{eq:sketch-clustering}
 \big\|\mathbb E_B(E_{A,B_1}^\dagger E_{B_3,C}^\dagger)
 {}-\mathbb E_B(E_{A,B_1}^\dagger)\otimes\mathbb E_B(E_{B_3,C}^\dagger)\big\|
 \\ \le K_2\ee^{-\kappa\ell}.
\end{multline}
Since $\mathbb E_B$ is contractive, the error in the factorization of $\rho_{AC}$ into $A$ and $C$  is at most the sum of the right-hand sides of~\eqref{eq:sketch-localization} and~\eqref{eq:sketch-clustering}.

Lemma~\ref{lem:boundary} also bounds the inverses of the partial Gibbs averages that appear in $\rho_A$ and $\rho_C$. Using this fact, Proposition~\ref{prop:long-mixing} bounds the mixing norm of \eqref{eq:mixing-cond} by a constant times the same sum, uniformly in the interval lengths. This gives exponential decay in $d(A,C)=|B|+1$. Here $\kappa$ is a clustering rate. Appendix~\ref{sec:mixing-interval} derives the two estimates. 

For Main result~\ref{thm:stretch}, we adapt the high-temperature expansion of~\cite[Prop.~2.2]{Strong}. For $T>T_{\rm high}$ (see Appendix~\ref{sec:cut-estimates}), Lemma~\ref{lem:boundary} gives the same uniform bounds on the inverses and replaces the right-hand side of~\eqref{eq:sketch-localization} by $K_1\ee^{-\frac{a}{2}\ell^\gamma}$.
The clustering theorem of \cite[Thm.~1]{KK} holds at every positive temperature. Combining it with Lemma~\ref{lem:two-cut-cov} gives $K_2\ee^{-\kappa\ell^{\gamma/(1+\gamma)}}$ on the right-hand side of~\eqref{eq:sketch-clustering}. Since $\gamma/(1+\gamma)<\gamma$, this second error determines the exponent in Main result~\ref{thm:stretch}.

In both cases, we extend the chain at both ends and pass the resulting bounds to the infinite-volume Gibbs state, as shown in Appendix~\ref{sec:interior-ltqo}. The corresponding bounds on the LTQO decay then follow from Eq.~\eqref{eq:sepcorr}.


\subsection{Low-temperature failure of LTQO and mixing}\label{sec:low-temperature}

We now show that the restriction to high temperatures in Main result~\ref{thm:stretch} is necessary in general. Let us consider a spin chain with Hilbert space $\mathbb C^4$ at each single site. We denote an empty and an occupied spin by $|0\rangle$ and $|1\rangle$, respectively, a blank by $|b\rangle$ and an emitter by $|f\rangle$. Write $\Pi^a\coloneqq|a\rangle\langle a|$ for $a \in \{ 0,1,b,f\}$ and $X\coloneqq|0\rangle\langle1|+|1\rangle\langle0|$. On a ring $\Lambda_V$ of odd length $V$, we define
\begin{equation}\label{eq:H}
 H_V\coloneqq -\sum_{i\in\Lambda_V}\sum_{s=1}^{(V-1)/2}
 \big(\ee^{-s^\gamma}\Pi_i^1X_{i+s}+\ee^{-s}X_i\Pi_{i+s}^f\big),
\end{equation}
where $0<\gamma\le1$. The two terms can be seen as extending the \emph{flip rule} of the East model~\cite{EastClassical,EastQuantum} to arbitrary distances. Any spin occupied with $|1\rangle$ induces flips to its right, whereas any emitter does it to its left (Fig.~\ref{fig:geometry}b). Any blank $|b\rangle$ remains fixed and cannot induce a flip at any other site.

Since the two terms act on orthogonal subspaces at site $i+s$, we have $J_s=\ee^{-s^\gamma}$. For $\gamma=1$, Main result~\ref{thm:exp} rules out an LTQO thermal phase transition. We now show that such a transition occurs for every $0<\gamma<1$.

\begin{mainresult}[Failure of LTQO and mixing]\label{thm:witness}
Consider the Hamiltonian~\eqref{eq:H} with $0<\gamma<1$. Then there exists a temperature $T_{\rm low}>0$, independent of the system size, such that for every $0<T<T_{\rm low}$ and all $s\ge1$,
\[
 \lambda_\beta(s)=2,\qquad \MC_\beta(s)=\infty.
\]
\end{mainresult}

Let us see how the same two measurements detect the failure of both conditions. Since both require bounds uniform in the lengths of $A$ and $C$, we may let these lengths grow with their separation $r$. We write $A_r$ and $C_r$ to make this dependence explicit. On $A_r$ the measurement selects a pattern of intervals of empty spins separated by blanks. We then ask how this affects the probability of finding no blanks in $C_r$ (Fig.~\ref{fig:geometry}c).\footnote{In Appendix~\ref{sec:pattern-thresholds} we show that changing only the pattern on $A_r$ allows us to detect the failure of thermal LTQO at higher temperatures.}

For each integer $r\ge1$, take $m\coloneqq\lceil\ee^{3r}\rceil$, let $d_1$ be the smallest power of two that is at least $8(r+1)$ and set $d_{j+1}\coloneqq 2^{d_j}$. We choose the intervals
\[
 \begin{aligned}
 A_r&\coloneqq [-r-d_{m+1},-r],\qquad C_r\coloneqq [0,r-1],\\
 I_j&\coloneqq [-r-2d_j,-r-d_j-2],\qquad 1\le j\le m.
 \end{aligned}
\]
Let $W_r\coloneqq\bigcup_{j=1}^m I_j$ be the set of sites required to be empty. The corresponding projectors are
\begin{equation}\label{eq:projectors}
 \begin{aligned}
 P_r&\coloneqq \prod_{x\in W_r}\Pi_x^0\prod_{x\in A_r\setminus W_r}\Pi_x^b,\\
 Q_r&\coloneqq \prod_{x\in C_r}(\one-\Pi_x^b).
 \end{aligned}
\end{equation}
Thus $Q_r=1$ allows any sequence of outcomes $0,1,f$ on $C_r$.  In equilibrium, even if we do not find any blank at the first $k<r$ sites of $C_r$, the probability of a blank at the next site is at least $\delta_{\beta,\gamma}>0$. Iterating this conditional bound through $C_r$ by the chain rule gives, for every $T>0$ and all $r\ge1$ (Lemma~\ref{lem:equilibrium} in Appendix~\ref{app:witness}),
\begin{equation}\label{eq:sketch-equilibrium}
 \omega_\beta(Q_r)\le(1-\delta_{\beta,\gamma})^r.
\end{equation}

At low temperature, however, conditioning on $P_r$ makes this exponentially unlikely outcome almost certain.
The proof is shown in Appendix~\ref{app:witness}, and we now sketch the main ideas behind it.

Let us fix $x\in C_r$ in a finite open chain $V\supseteq A_r\cup C_r$. To estimate the conditional probability after measuring $P_r$, we compare the Gibbs weights $W_\alpha\coloneqq\Tr(P_r\Pi_x^\alpha\ee^{-\beta H_V})$ for a blank ($\alpha=b$) and an emitter ($\alpha=f$) at $x$, since their relative ratio allows us to bound $\omega_\beta(Q_r | P_r)$ through $\omega_\beta^V(\Pi_x^b\mid P_r)\le W_b/W_f$. 
Expanding $\ee^{-\beta H_V}$ we can write $W_\alpha$ as a sum of non-negative weights over closed paths of working-spin flips on $V\setminus\{x\}$ (with spins in region $W_r$ starting and ending in $|0\rangle$ and site $x$ fixed in $|\alpha\rangle$). Given that $b$ does not appear in the Hamiltonian, every flip amplitude is no larger for $\alpha=b$ than for $\alpha=f$.

We separate the contributions to that ratio of two types of paths on the lattice. On paths that flip at least one spin in every $I_2,\ldots,I_m$, the surrounding blanks in $P_r$ suppress contributions from the left on the \emph{first} flip in each $I_j$; since $A_r$ has no emitters, the emitter at $x$ provides at least a fraction $\eta_r\coloneqq(1-\ee^{-1})\ee^{-2r}$ of the amplitudes for the first flips in each $I_j$, so replacing $f$ by $b$ reduces the path weight by $(1-\eta_r)^{m-1}$. Now, letting $M_j$ denote the contribution to $W_f$ of the remaining paths that never touch a given $I_j$, we obtain
\[
 \omega_\beta^V(\Pi_x^b\mid P_r)\le\frac{W_b}{W_f}
 \le (1-\eta_r)^{m-1}+\sum_{j=2}^m\frac{M_j}{W_f}.
\]
We thus need to bound $M_j/W_f$. This is done in Appendix~\ref{app:witness} by considering the \emph{return weight} defined as $R_n(t)\coloneqq\langle 1,0^n|\ee^{-tH_{[0,n]}}|1,0^n\rangle$. We show it has a well-defined exponential rate $p_\gamma(t)\coloneqq\lim_{n\to\infty}n^{-1}\log R_n(t)$ (Proposition~\ref{prop:limits}) which, for $0<\gamma<1$, diverges at large $t$ and crosses $4$ at a unique $T_{\rm low}>0$ with $p_\gamma(1/T_{\rm low})=4$ (Proposition~\ref{prop:rate}). For $T<T_{\rm low}$, choosing $t<\beta$ with $p_\gamma(t)>4$ yields $M_j/W_f\le\ee^{-cd_j}$ ($j\ge2$, $c>0$) for large $r$ as $r/d_2\to0$, giving Proposition~\ref{prop:comparison}:
\[
 \omega_\beta^V(\Pi_x^b\mid P_r)\le\ee^{-(m-1)\eta_r}+m\ee^{-cd_2}.
\]

Since $(m-1)\eta_r$ grows as $\ee^r$ and $d_2\ge2^{8(r+1)}$, summing over $x\in C_r$ and taking $V\uparrow\mathbb Z$ at fixed $r$ gives, for some $b_{\beta,\gamma}>0$ and all sufficiently large $r$,
\begin{equation}\label{eq:sketch-conditional}
 1-\omega_\beta(Q_r | P_r)\le\exp[-b_{\beta,\gamma}\ee^r].
\end{equation}

To see the connection to LTQO, we consider the \textit{absolute change} in the probability of finding no blanks in $C_r$ upon conditioning on $P_r$. Fix $s\ge1$,   and take $O_A=P_r$ and $O_C=2Q_r-\one$ in~\eqref{def:ltqo-decay} so that, for every $r\ge s$,
\[
 \tfrac12\lambda_\beta(s)\ge
 \left|\omega_\beta(Q_r | P_r)-\omega_\beta(Q_r)\right|.
\]
By~\eqref{eq:sketch-equilibrium} and~\eqref{eq:sketch-conditional}, this difference tends to one as $r\to\infty$. Since $\lambda_\beta(s)\le2$ trivially, we conclude that $\lambda_\beta(s)=2$.

The mixing condition also controls the \emph{relative change} in the same probability. Applying~\eqref{eq:mixing-1} to $P_r$ and $Q_r$ gives, for every $r\ge s$,
\[
 \MC_\beta(s)\ge
 \left|\frac{\omega_\beta(Q_r | P_r)}{\omega_\beta(Q_r)}-1\right|.
\]
As $r\to\infty$, the numerator tends to one and the denominator to zero, so $\MC_\beta(s)=\infty$. This proves Main result~\ref{thm:witness} and, together with the high-temperature bound of Main result~\ref{thm:stretch}, establishes the LTQO thermal phase transition.

\section{Discussion}
 We have shown that one-dimensional quantum spin chains can exhibit a thermal phase transition that is invisible to the usual signatures. This transition is instead revealed by the LTQO property, which captures how conditioning on measurement outcomes in one region affects the state of a distant region.

For exponentially-decaying interactions, we proved that this influence decays exponentially at every positive temperature, ruling out the LTQO thermal phase transitions. For stretched-exponentially-decaying interactions, we established a corresponding stretched-exponential bound at sufficiently high temperatures. However, we constructed an explicit Hamiltonian for which this influence persists over arbitrarily large distances at sufficiently low temperatures. Remarkably, this transition occurs even though correlations decay as a stretched-exponential and the free-energy density remains analytic at every positive temperature~\cite{KK,LongRange}.

Our results thus reveal a purely quantum mechanism for thermal phase transitions in one dimension, and highlight the role of conditional measurement statistics in detecting forms of order that remain hidden from conventional thermodynamic probes. 

The same construction also yields similar results, including the existence of a thermal phase transition, for the mixing condition, a stronger notion of correlation decay than LTQO that arises naturally in the study of mixing times for quantum dissipative processes. Whether the two transitions occur at the same threshold temperature remains an open question.

Several other questions remain for future work. Of particular interest is determining how small the support of the observables detecting the LTQO transition can be. Reducing the number of spins involved in these measurements could open the way to the experimental observation of this transition.

\begin{acknowledgments}
\begin{samepage}
\newcommand{\MICIUfunding}{\mbox{MICIU}/\allowbreak AEI/\allowbreak 10.13039/\allowbreak 501100011033}

We are grateful to Matteo Scandi and Antonio Pérez-Hernández for insightful discussions during the preparation of this manuscript.
We thank the Isaac Newton Institute for Mathematical Sciences in Cambridge for its support and hospitality during the programme \emph{Mathematics of Many-Body Entanglement}, where part of this work was carried out. This work was supported by EPSRC grant EP/Z000580/1.

Á.C.\ acknowledges support from the Deutsche Forschungsgemeinschaft (DFG, German Research Foundation) through TRR~352 (Project-ID~470903074).
Á.M.A.\ acknowledges support from the Spanish Agencia Estatal de Investigación through grants \mbox{PID2023-150847NA-I00}, EUR2025-164823 and PCI2024-153448. These grants are funded by \MICIUfunding\ and co-funded by the European Union. He also acknowledges support through the research line \emph{Quantum Matter and Fields} of project CEX2025-001574-S, funded by \MICIUfunding.

D.P.-G.\ acknowledges support from the Spanish Ministry of Science, Innovation and Universities through grants CEX2023-001347-S and PID2023-146758NB-I00 (\MICIUfunding), the Comunidad de Madrid (TEC-2024/COM-84-QUITEMAD-CM) and the Universidad Complutense de Madrid (FEI-EU-22-06).

Á.C.\ and Á.M.A.\ also acknowledge support through \mbox{QuantERA~II}, funded by the European Union's Horizon~2020 research and innovation programme under grant agreement No.~101017733.

\end{samepage}
\end{acknowledgments}

\section*{AI Statement}
We used ChatGPT 6.2 Astra to derive the main results of this paper and their proofs, although the manuscript has been largely rewritten by us. We also used it to check references, edit the text and create the figures. We take full responsibility for the final manuscript.

\bibliography{the_tails_matter_short}

\onecolumngrid
\clearpage
\appendix
\raggedbottom
\clubpenalty=7000
\widowpenalty=7000
\displaywidowpenalty=7000
\section{Upper bounds for the mixing condition}\label{app:upper}

Consider a quantum spin chain on $\mathbb Z$ with single-site Hilbert space $\mathbb C^d$, $d<\infty$.
For a finite set $X\subset\mathbb Z$, let $\mathcal A_X\coloneqq\bigotimes_{x\in X}M_d(\mathbb C)$
be its operator algebra, consisting of all linear operators on $\bigotimes_{x\in X}\mathbb C^d$.
Let $h_i\in\mathcal A_{\{i\}}$ and $h_{ij}\in\mathcal A_{\{i,j\}}$ be self-adjoint.
On each finite interval $X$, we consider the $2$-local Hamiltonian given by
\[
 H_X\coloneqq\sum_{i\in X}h_i+\sum_{\substack{i,j\in X\\i<j}}h_{ij}.
\]
Assume that there exist $a,J_0>0$ and $0<\gamma\le1$ such that
\[
 \sup_{i\in\mathbb Z}\|h_i\|<\infty,\qquad
 \|h_{ij}\|\le J_0\ee^{-a|i-j|^\gamma}\quad(i<j).
\]
We say that the interactions are exponentially-decaying for $\gamma=1$ and stretched exponential for $0<\gamma<1$.
At inverse temperature $\beta>0$, the partition function and Gibbs state on $X$ are
\[
 Z_X\coloneqq\Tr\big(\ee^{-\beta H_X}\big),\qquad
 \rho^X\coloneqq\frac{\ee^{-\beta H_X}}{Z_X}.
\]
In order to introduce expectations with respect to the marginals of the Gibbs state,
for a disjoint set $Y$, averaging over $X$ defines the maps
\[
 \begin{aligned}
 \omega_X:\mathcal A_X&\longrightarrow\mathbb C,
 &\omega_X(U)&\coloneqq\Tr(\rho^X U),\\
 \mathbb E_X:\mathcal A_{X\cup Y}&\longrightarrow\mathcal A_Y,
 &\mathbb E_X(Q)&\coloneqq\operatorname{tr}_X\!\big[(\rho^X\otimes\one_Y)Q\big].
 \end{aligned}
\]
Here $\operatorname{tr}_X$ is the ordinary partial trace, so
$\mathbb E_X(U\otimes W)=\omega_X(U)\,W$ for $W\in\mathcal A_Y$.
For $Y=\varnothing$ this reduces to $\omega_X$. In a finite volume $I\supseteq X$,
we write $\rho_X\coloneqq\operatorname{tr}_{I\setminus X}\rho^I$ for the marginal on $X$.
For a fixed local observable $U\in\mathcal A_X$, let the finite intervals $I\supseteq X$
increase to $\mathbb Z$. Its expectation in the thermodynamic limit is
\[
 \omega(U)\coloneqq\lim_{I\uparrow\mathbb Z}\omega_I(U\otimes\one_{I\setminus X})
 =\lim_{I\uparrow\mathbb Z}\Tr\!\big[(\operatorname{tr}_{I\setminus X}\rho^I)U\big].
\]

Given $V \subset \mathbb{Z}$ and $A,C \subset V$, we upper-bound the mixing norm $\|\rho_{AC}(\rho_A\otimes\rho_C)^{-1}-\one\|$ in terms of
$r=d(A,C)$, uniformly in the lengths of $A$ and $C$. For translation-invariant exponential
interactions the bound is exponential at every positive temperature~\cite{BCPH}. For stretched-exponential
interactions we obtain the upper bound $C_\beta\exp[-c_\beta r^{\gamma/(1+\gamma)}]$ at sufficiently high temperature.
Throughout this appendix, $c_\beta,C_\beta,C'_\beta$ and $K_\beta$ denote finite positive constants that may depend on $\beta$, the interaction and the single-site dimension $d$. Their values may change between estimates.

\begin{figure}[htbp]
\centering
\includegraphics[width=.76\linewidth]{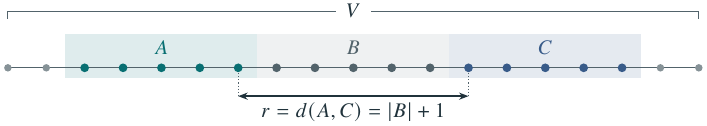}
\caption{Intervals in the finite chain $V$. The distance arrow joins the last site of $A$ to the first site of $C$, spanning $|B|+1$ bonds. The unshaded exterior intervals may be empty.}
\label{fig:buffer-geometry}
\end{figure}

The strategy of the proof is as follows: Let $B$ be the interval between $A$ and $C$. We first localize the expansionals near the cuts
$A|B$ and $B|C$ (Fig.~\ref{fig:buffer-geometry}) and bound the inverses of their partial Gibbs averages. We then use decay of
covariances in $B$ to control $\mathbb E_B(UW)-\mathbb E_B(U)\mathbb E_B(W)$ for operators
$U,W$ supported near opposite ends of $B$. Together these estimates give the finite-volume mixing bound,
which we subsequently pass to the thermodynamic limit, to obtain the same decay rates for LTQO.

\subsection{Expansionals at one and two cuts}\label{sec:cut-estimates}

For adjacent intervals $X,Y$ and $0\le u\le\beta$, \textit{Araki's expansionals} are given by~\cite{Araki}
\[
 E_{X,Y}(u)\coloneqq\ee^{-uH_{XY}}\ee^{u(H_X+H_Y)}.
\]

To estimate the expansionals, we introduce a norm that weights each term by the number of sites on which it acts.
For $Q\in\mathcal A_X$ and $w\ge0$, set
\[
 \|Q\|_w\coloneqq\inf_{\substack{Q=\sum_{S\subseteq X} Q_S\\ Q_S\in\mathcal A_S}}
 \sum_{S\subseteq X}\ee^{w|S|}\|Q_S\|.
\]
Here $\|Q_S\|$ is the operator norm. At $w=0$, every decomposition satisfies
$\|Q\|\le\sum_{S\subseteq X}\|Q_S\|$ by the triangle inequality.
The choice $Q_X=Q$ and $Q_S=0$ for $S\ne X$ attains this lower bound, so $\|Q\|_0=\|Q\|$.
Taking the normalized partial trace over any sites added to $X$ leaves the infimum unchanged.
At $w=2\log d$ the weight $d^{2|S|}$ counts the matrix units on $S$. 

Fix $\mu\coloneqq a/2$. For $0\le\nu\le\mu$, define the weighted interaction strength per site by
\[
 g_\nu\coloneqq\sup_{x\in\mathbb Z}\sum_{Z\ni x}\ee^{\nu(\operatorname{diam}Z)^\gamma}\|h_Z\|,
\]
where $Z$ ranges over single sites and pairs.

We partition the chain into two or three consecutive intervals, denoted by $X|Y$ or $L|X|R$, where each bar marks a cut between neighbouring sites.
At most $k$ pairs at distance $k$ cross each cut. In either partition, the sum of $\|h_{ij}\|$ over pairs with endpoints in different intervals is bounded by
\[
 B_*\coloneqq 4J_0\sum_{k\ge1}k\ee^{-ak^\gamma}.
\]
Now we separate between the two cases discussed above, depending on the decay of the interactions. For $\gamma=1$ we allow all $\beta>0$ and $w\ge0$. For $0<\gamma<1$ we take
$0\le w\le2\log d$ and impose the sufficient high-temperature condition
\begin{equation}\label{eq:hot}
 0<\beta<\beta_{\rm hot}\coloneqq
 \min\big\{(4d^2g_\mu)^{-1},\log(3/2)/(4B_*)\big\}.
\end{equation}
We choose these two bounds in the proof of Lemma~\ref{lem:boundary}.
The first gives $2\beta d^2g_\mu<1/2$ in the weighted commutator series.
The second gives $\ee^{4\beta B_*}-1<1/2$, which bounds the distance of the partial Gibbs average from the identity and hence controls its inverse.

\begin{figure}[htbp]
\centering
\includegraphics[width=.80\linewidth]{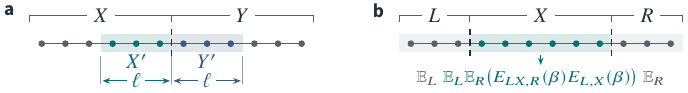}
\caption{\textbf{a,} The highlighted intervals $X'$ and $Y'$ retain the $\ell$ sites nearest the cut ($\ell=3$ shown).
\textbf{b,} Averaging $E_{LX,R}(\beta)E_{L,X}(\beta)$ in the isolated Gibbs states on $L$ and $R$ yields the operator on $X$ whose inverse is bounded in~\eqref{eq:partial-inverse}.}
\label{fig:expansional-cuts}
\end{figure}

\begin{lemma}[Expansionals and their partial traces]\label{lem:boundary}
Fix an inverse temperature $\beta>0$, a weight $w\ge0$ and an integer $\ell\ge1$.
For $0<\gamma<1$, assume in addition that $\beta<\beta_{\rm hot}$ and $w\le2\log d$.
Let $X,Y$ be adjacent intervals, and let $X'\subseteq X$, $Y'\subseteq Y$
retain the nearest $\ell$ sites on each side of the cut (the entire side if shorter), as in Fig.~\ref{fig:expansional-cuts}\textup{a}.
The bounds below hold with finite positive constants $C_\beta$ and $C_{\beta,w}$ independent of the intervals, $\ell$ and $u$. Both may depend on $\beta$, and $C_{\beta,w}$ may also depend on $w$.
For $\varepsilon=\pm1$ and $0\le u\le\beta$,
\begin{equation}\label{eq:cut-local}
 \|E_{X,Y}(u)^\varepsilon\|_w\le C_{\beta,w},\qquad
 \|E_{X,Y}(u)^\varepsilon-E_{X',Y'}(u)^\varepsilon\|_w
 \le C_{\beta,w}\ee^{-\mu\ell^\gamma}.
\end{equation}
For $I=LXR$ in spatial order, the partial Gibbs average over $L$ and $R$ is invertible on $X$ (Fig.~\ref{fig:expansional-cuts}\textup{b}),
\begin{equation}\label{eq:partial-inverse}
 \big\|\big[\mathbb E_L\mathbb E_R\!\left(E_{LX,R}(\beta)E_{L,X}(\beta)\right)\big]^{-1}\big\|\le C_\beta .
\end{equation}
For an empty end interval we use $H_\varnothing=0$, $Z_\varnothing=1$ and the identity map $\mathbb E_\varnothing$. This includes both one-cut bounds. Both estimates hold for the adjoints.
\end{lemma}

\begin{proof}
\textbf{Estimate~\eqref{eq:cut-local} - localization at one cut  .}
We use the nested commutator expansion of~\cite{Strong}, where the expansionals are localized at sufficiently high temperature. For exponential interactions in one dimension, the complex-time estimate of~\cite{LongRange} allows us to treat every $\beta>0$.
For one cut $X|Y$, we write $E(u)\coloneqq E_{X,Y}(u)=\ee^{-uH_{XY}}\ee^{u(H_X+H_Y)}$.
To compare $E(u)$ with $E_{X',Y'}(u)$, we track how far each term in the expansion reaches from the cut. Differentiation gives
\[
 E(0)=\one,\qquad
 E'(u)=-E(u)\,\ee^{-u(H_X+H_Y)}(H_{XY}-H_X-H_Y)\ee^{u(H_X+H_Y)}.
\]
Since $H_{XY}-H_X-H_Y=\sum_{i\in X,\,j\in Y}h_{ij}$, it suffices to expand the conjugation of each $h_{ij}$. Fix $i\in X$, $j\in Y$ and write $k\coloneqq j-i$.
Let $\mathcal Z$ consist of all sets of one or two lattice sites lying entirely in $X$ or entirely in $Y$, so that $H_X+H_Y=\sum_{Z\in\mathcal Z}h_Z$. With $\operatorname{ad}_A(B)\coloneqq[A,B]$, we have
\[
 \ee^{-u(H_X+H_Y)}h_{ij}\ee^{u(H_X+H_Y)}
 =\sum_{n=0}^{\infty}\frac{(-u)^n}{n!}
   \sum_{(Z_1,\ldots,Z_n)\in\mathcal Z^n}
   \operatorname{ad}_{h_{Z_n}}\cdots\operatorname{ad}_{h_{Z_1}}(h_{ij}).
\]
The term at $n=0$ is $h_{ij}$. For fixed finite $X,Y$, the series converges absolutely in operator norm by $\|[A,B]\|\le2\|A\|\|B\|$.

For each ordered tuple, set $S_0\coloneqq\{i,j\}$ and $S_m\coloneqq S_{m-1}\cup Z_m$ for $1\le m\le n$. The first $m-1$ commutators give an operator in $\mathcal A_{S_{m-1}}$. If $Z_m\cap S_{m-1}=\varnothing$, this operator commutes with $h_{Z_m}$ and the entire term vanishes. Thus we may restrict the sum to tuples satisfying
\[
 Z_m\cap S_{m-1}\ne\varnothing\qquad(1\le m\le n).
\]
Let $\mathcal B\coloneqq\{\max X,\min Y\}$ be the two sites on either side of the cut. For $S\ne\varnothing$, the farthest site of $S$ lies at distance $R(S)\coloneqq\max_{x\in S}\min_{y\in\mathcal B}|x-y|$ from this pair. We set $R(\varnothing)\coloneqq0$.
For the retained tuples, $|Z_m|\le2$ and the overlap imply $|S_m|\le |S_{m-1}|+1$ and $R(S_m)\le R(S_{m-1})+\operatorname{diam}Z_m$.
Since $R(S_0)\le k$ and $0<\gamma\le1$, iteration gives, for $S\coloneqq S_n$,
\[
 |S|\le n+2,\qquad R(S)^\gamma\le k^\gamma+
                      \sum_{m=1}^n(\operatorname{diam}Z_m)^\gamma .
\]
For a decomposition $Q=\sum_S Q_S$, the sum defining $\|Q\|_w$ counts each term as $\ee^{w|S|}\|Q_S\|$, with one factor $\ee^w$ for each site in $S$. At order $n$, the first bound gives $\ee^{w|S|}\le\ee^{2w}(\ee^w)^n$.
The second bound controls how far the sites in $S$ can reach from the cut through one long interaction or several shorter ones. A term omitted by truncation to $X'Y'$ must reach distance at least $\ell$. This motivates weighting each term by $\ee^{w|S|+\nu R(S)^\gamma}$, with $0\le\nu\le\mu$.
At most $k$ pairs of length $k$ cross the cut, so their total weighted contribution, summed over $k$, is at most $A_{w,\nu}\coloneqq J_0\ee^{2w}\sum_{k\ge1}k\ee^{-(a-\nu)k^\gamma}$.
Each subsequent interaction contributes a factor $\ee^{w+\nu(\operatorname{diam}Z_j)^\gamma}\|h_{Z_j}\|$, in addition to the factor of two from the commutator.

\underline{For $\gamma=1$}, the weighted pair strengths still decay exponentially,
\[
 \ee^{w+\nu r}\|h_{x,x+r}\|\le\ee^w J_0\ee^{-(a-\nu)r},\qquad a-\nu\ge a/2>0.
\]
For this upper bound we may add each on-site weight to a neighbouring bond.
The absolute commutator estimate of~\cite{LongRange} for an initial support of two sites then applies uniformly in their separation and in $0\le u\le\beta$, for every finite $\beta$. Summing over the initial crossing pairs gives an upper bound $C_{\beta,w,\nu}A_{w,\nu}$ independent of $X,Y$.

\underline{For $0<\gamma<1$}, we sum the series directly. After $j$ steps there are at most $j+2$ sites that the next interaction can meet, each contributing weighted interaction strength at most $\ee^w g_\nu$.
Thus the weighted commutator series is bounded by
\[
 A_{w,\nu}\sum_{n\ge0}\frac{(2u\ee^w g_\nu)^n}{n!}
      \prod_{j=0}^{n-1}(j+2)
 =\frac{A_{w,\nu}}{(1-2u\ee^w g_\nu)^2}\le4A_{w,\nu}.
\]
The last inequality follows from~\eqref{eq:hot}, since $2u\ee^w g_\nu\le 2\beta d^2g_\mu<1/2$.
In either case, let $M$ denote the bound on the weighted commutator series.
For $T\subseteq X\cup Y$, collect the terms with site set $T$ by defining
\[
 \Phi_T(t)\coloneqq
 \sum_{n\ge0}\frac{(-t)^n}{n!}
 \sum_{\substack{i\in X,\ j\in Y,\ (Z_1,\ldots,Z_n)\in\mathcal Z^n\\
                  \{i,j\}\cup Z_1\cup\cdots\cup Z_n=T}}
 \operatorname{ad}_{h_{Z_n}}\cdots\operatorname{ad}_{h_{Z_1}}(h_{ij}).
\]
Then $E'(t)=-E(t)\sum_T\Phi_T(t)$ and $(E^{-1})'(t)=\sum_T\Phi_T(t)\,E(t)^{-1}$.
For $\varepsilon\in\{1,-1\}$, set $E_\varnothing^{(\varepsilon)}(u)\coloneqq\one$.
For $\varnothing\ne S\subseteq X\cup Y$, iteration gives
\[
 E_S^{(\varepsilon)}(u)\coloneqq
 \sum_{m\ge1}(-\varepsilon)^m
 \sum_{\substack{T_1,\ldots,T_m\subseteq S\\T_1\cup\cdots\cup T_m=S}}
 \int_{0<t_1<\cdots<t_m<u}
 \begin{cases}
 \Phi_{T_1}(t_1)\cdots\Phi_{T_m}(t_m), & \varepsilon=1,\\
 \Phi_{T_m}(t_m)\cdots\Phi_{T_1}(t_1), & \varepsilon=-1
 \end{cases}
 \,\mathrm dt_1\cdots\mathrm dt_m .
\]

Since the weight is submultiplicative under unions, the total weighted contribution of the terms with $m$ factors is at most $(uM)^m/m!$. Hence
\[
 E(u)^\varepsilon=\sum_{S\subseteq X\cup Y} E_S^{(\varepsilon)}(u),\qquad
 \sum_{S\subseteq X\cup Y}\ee^{w|S|+\nu R(S)^\gamma}\|E_S^{(\varepsilon)}(u)\|
 \le\sum_{m\ge0}\frac{(uM)^m}{m!}=\ee^{uM}.
\]
This gives the first bound in~\eqref{eq:cut-local} at $\nu=0$. To obtain the second, observe that every term whose interactions lie in $X'Y'$ occurs unchanged in the truncated expansion. The remaining terms reach beyond the retained sites, so $R(S)\ge\ell$. Taking $\nu=\mu$ in the same sum gives the factor $\ee^{-\mu\ell^\gamma}$.
For $I_\ell\coloneqq X'Y'$, the truncated expansional belongs to $\mathcal A_{I_\ell}$.
Thus \eqref{eq:cut-local} at $w=0$ bounds the distance to the local algebra used in~\cite{BCPH},
\[
 \|E_{X,Y}(u)^\varepsilon\|_{I_\ell}
 \coloneqq\inf_{P\in\mathcal A_{I_\ell}}\|E_{X,Y}(u)^\varepsilon-P\|
 \le\|E_{X,Y}(u)^\varepsilon-E_{X',Y'}(u)^\varepsilon\|
 \le C_{\beta,0}\ee^{-\mu\ell^\gamma}.
\]

\smallskip
\textbf{Estimate~\eqref{eq:partial-inverse} - inverse of the partial Gibbs average.}
For the two cuts $L|X|R$, the expansional factors as
\[
 F(u)\coloneqq\ee^{-uH_{LXR}}\ee^{u(H_L+H_X+H_R)}
 =E_{LX,R}(u)E_{L,X}(u).
\]
We may thus apply the one-cut estimate to each factor, in reverse order for $F(u)^{-1}$.
Taking $\mathcal B$ to be the union of the pairs of neighbouring sites at $L|X$ and $X|R$ only decreases the radius assigned to each factor. The weighted sum for the product is consequently at most $\ee^{2uM}$.

Averaging first over $R$ gives
\[
 S_X\coloneqq\mathbb E_L\mathbb E_R(F(\beta))
 =\mathbb E_L\!\left[\mathbb E_R(E_{LX,R}(\beta))\,E_{L,X}(\beta)\right].
\]
Both factors inside $\mathbb E_L$ can act on $L$, so we bound the inverse of their average directly.
\underline{For $0<\gamma<1$}, condition~\eqref{eq:hot} makes the average close to the identity. Indeed, at $w=\nu=0$ we have $M\le4A_{0,0}=B_*$. Removing the constant term from the product of the two series and using contractivity of the average gives
\[
 \|S_X-\one\|\le\|F(\beta)-\one\|\le\ee^{2\beta M}-1<\tfrac12,
 \qquad \|S_X^{-1}\|\le2 .
\]
\underline{For $\gamma=1$}, we obtain a lower bound valid at any $\beta$ by passing to $t\coloneqq\beta/2$. Cyclicity of the partial traces over $L$ and $R$ gives
\[
 P\coloneqq\mathbb E_L\mathbb E_R(F(t)^\dagger F(t))\ge c_\beta\one,\qquad
 S_X=\ee^{-tH_X}P\ee^{tH_X},
\]
where the lower bound follows from $F(t)^\dagger F(t)\ge\|F(t)^{-1}\|^{-2}\one$ and positivity of the average.
It remains to control the conjugation by $\ee^{-tH_X}$ uniformly in $|X|$.
For an integer $m\ge1$, write $X=X_-X_0X_+$ in spatial order. If $|X|>2m$, take $|X_-|=|X_+|=m$. Otherwise, take $X_0=\varnothing$ and split $X$ into two intervals of length at most $m$.
For $Q\in\mathcal A_X$, set $\tau_{X_0}(Q)\coloneqq\ee^{-tH_{X_0}}Q\ee^{tH_{X_0}}$.
The complex-time locality estimate in~\cite{LongRange} gives $\|\tau_{X_0}(Q_S)\|\le b^{|S|}\|Q_S\|$ with $b=b_\beta\ge1$.
Taking $w=\log b$ and $\nu=\mu$ in the weighted bound for $F(t)$, then multiplying and averaging, gives
\[
 P=\sum_S P_S,\qquad \sum_S b^{|S|}\ee^{\mu R(S)}\|P_S\|\le C_\beta .
\]

Only terms with $S\cap X_0\ne\varnothing$ can change under $\tau_{X_0}$, and each such term has $R(S)\ge m$. Hence
\[
 \|\tau_{X_0}(P)-P\|\le 2\sum_{S\cap X_0\ne\varnothing}b^{|S|}\|P_S\|
 \le 2C_\beta\ee^{-\mu m}<c_\beta/2
\]
for $m$ sufficiently large, independently of $|X|$. Since $\|P^{-1}\|\le1/c_\beta$, this gives $\|\tau_{X_0}(P)^{-1}\|\le2/c_\beta$.
To recover the conjugation on all of $X$, we restore the two end intervals using the same factorization as before,
\[
 D\coloneqq\ee^{-tH_X}\ee^{tH_{X_0}}
 =E_{X_-X_0,X_+}(t) E_{X_-,X_0}(t)\ee^{-t(H_{X_-}+H_{X_+})},
 \qquad S_X^{-1}=D\tau_{X_0}(P)^{-1}D^{-1}.
\]
The end Hamiltonians have norms at most $mg_0$, so~\eqref{eq:cut-local} gives $\|D^{\pm1}\|\le C_\beta\ee^{2tmg_0}$. With $m$ fixed, the bound on $\tau_{X_0}(P)^{-1}$ now yields~\eqref{eq:partial-inverse}. The same estimates hold for the adjoints since the weighted norm is invariant under adjoints and
$\mathbb E_L\mathbb E_R(Q^\dagger)=\mathbb E_L\mathbb E_R(Q)^\dagger$.
\end{proof}

\subsection{Clustering across the buffer}\label{sec:buffer-clustering}

By Lemma~\ref{lem:boundary}, we can localize the expansionals at $A|B$ and $B|C$ near their respective cuts. Another ingredient that we need in the proof of Proposition~\ref{prop:long-mixing} is the decay of correlations between the ends of $B$. It controls the difference between the Gibbs average of the product of the two localized expansionals and the product of their Gibbs averages.
For a finite open chain $J$, let $X,Y\subseteq J$ be intervals with $X$ to the left of $Y$. The covariance of $U\in\mathcal A_X$ and $W\in\mathcal A_Y$ in the Gibbs state $\rho^J$ is
\[
 \Cov_{\omega_J}(U,W)\coloneqq\omega_J(UW)-\omega_J(U)\omega_J(W),
 \qquad \omega_J(O)=\Tr(\rho^J O).
\]
For the given interaction and inverse temperature $\beta$, the smallest uniform upper bound on the absolute covariance of operators of norm at most one and separation at least $s$ is
\begin{equation}\label{eq:buffer-input}
 f_\beta(s)\coloneqq
 \sup_{\substack{J\ \mathrm{finite},\ X,Y\subseteq J\\ d(X,Y)\ge s}}
 \ \sup_{\substack{U\in\mathcal A_X,\ W\in\mathcal A_Y\\
                      \|U\|,\|W\|\le1}}
 \big|\Cov_{\omega_J}(U,W)\big|.
\end{equation}
For every $\beta>0$, finite-volume clustering gives constants $K_\beta,c_\beta>0$, independent of the lengths of $J$, $X$ and $Y$, such that
\begin{equation}\label{eq:scalar-rates}
 f_\beta(s)\le K_\beta
 \begin{cases}
  \ee^{-c_\beta s^{\gamma/(1+\gamma)}}, &0<\gamma<1,\\
  \ee^{-c_\beta s}, &\gamma=1\text{ and the interaction is translation invariant}.
 \end{cases}
\end{equation}
The stretched-exponential bound follows from~\cite[Thm.~1]{KK} and the exponential bound from the finite-volume argument in~\cite[proof of Thm.~7]{LongRange}.\footnote{For an arbitrary chain length, extend $J$ on the right to the next length treated in the proof. The inverse expansional at the added cut recovers the Gibbs expectations on $J$ after normalization. By~\eqref{eq:cut-local}, truncating it to $\lfloor s/2\rfloor$ sites on each side costs $O_\beta(\ee^{-\mu s/2})$ and leaves it at distance at least $s/2$ from $X$, so the covariance still decays exponentially.}

For the localized expansionals, the partial Gibbs average over $B$ leaves an operator on $AC$. Taking matrix elements on $A$ and $C$ reduces the factorization error to scalar covariances in the Gibbs state on $B$, where we can apply~\eqref{eq:buffer-input} with $J=B$.

\begin{figure}[!htb]
\centering
\includegraphics[width=.76\linewidth]{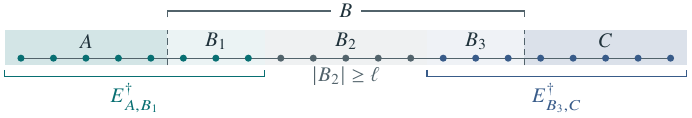}
\caption{The brackets mark the intervals supporting $U$ and $W$ in Lemma~\ref{lem:two-cut-cov}, separated by $B_2$. The labels below the brackets show the expansionals used in Proposition~\ref{prop:long-mixing}, where $|B_1|=|B_3|=\ell$ ($\ell=3$ shown).}
\label{fig:buffer-splitting}
\end{figure}

\begin{lemma}[Clustering of two partial expectations]\label{lem:two-cut-cov}
Let $A,B_1,B_2,B_3,C$ be consecutive intervals as in Fig.~\ref{fig:buffer-splitting}, with $B\coloneqq B_1B_2B_3$ and $|B_2|\ge\ell$. For $U\in\mathcal A_{AB_1}$,
$W\in\mathcal A_{B_3C}$ and $w\coloneqq2\log d$,
\begin{equation}\label{eq:two-cut-cov}
 \big\|\mathbb E_B(UW)-\mathbb E_B(U)\mathbb E_B(W)\big\|
 \le f_\beta(\ell)\,\|U\|_w\,\|W\|.
\end{equation}
\end{lemma}
\begin{proof}
We adapt the tensor-product decomposition in~\cite[Lem.~8.6]{BCPH}. First fix $V\in\mathcal A_{B_1}$. For unit vectors $u,v\in(\mathbb C^d)^{\otimes |C|}$, set
\[
 W_{uv}\coloneqq(\one_{B_3}\otimes\langle u|)\,W\,(\one_{B_3}\otimes|v\rangle)\in\mathcal A_{B_3}.
\]
The $(u,v)$ matrix element of $\mathbb E_B(VW)-\omega_B(V)\mathbb E_B(W)$ is $\Cov_{\omega_B}(V,W_{uv})$. Since $d(B_1,B_3)\ge\ell$ and $\|W_{uv}\|\le\|W\|$, it follows from~\eqref{eq:buffer-input} that
\[
 \big\|\mathbb E_B(VW)-\omega_B(V)\mathbb E_B(W)\big\|
 =\sup_{\|u\|=\|v\|=1}\big|\Cov_{\omega_B}(V,W_{uv})\big|
 \le f_\beta(\ell)\,\|V\|\,\|W\|.
\]

Now take any decomposition $U=\sum_{S\subseteq AB_1}U_S$ with $U_S\in\mathcal A_S$. In matrix units $e_{ij}$ on $S\cap A$, write
\[
 U_S=\sum_{i,j=1}^{d^{|S\cap A|}} e_{ij}\otimes U_{ij}^S,
 \qquad U_{ij}^S\in\mathcal A_{S\cap B_1},\qquad \|U_{ij}^S\|\le\|U_S\|.
\]
The partial Gibbs average acts only on $B$, so
\[
 \mathbb E_B(U_SW)-\mathbb E_B(U_S)\mathbb E_B(W)
 =\sum_{i,j}e_{ij}\otimes
   \big[\mathbb E_B(U_{ij}^S W)-\omega_B(U_{ij}^S)\mathbb E_B(W)\big].
\]
Applying the preceding bound to each $U_{ij}^S$ and summing over $S$ gives
\[
 \begin{aligned}
 \big\|\mathbb E_B(UW)-\mathbb E_B(U)\mathbb E_B(W)\big\|
 &\le f_\beta(\ell)\,\|W\|\sum_S d^{2|S\cap A|}\|U_S\|\\
 &\le f_\beta(\ell)\,\|W\|\sum_S\ee^{w|S|}\|U_S\|,
 \end{aligned}
\]
where $w=2\log d$. Taking the infimum over all such decompositions proves~\eqref{eq:two-cut-cov}.
\end{proof}

\subsection{The finite-volume mixing bound}\label{sec:mixing-interval}

{In this section, we prove Proposition~\ref{prop:long-mixing}, which gives the finite-volume estimate from which Main result~\ref{thm:exp} and the high-temperature part of Main result~\ref{thm:stretch} follow.} Section~\ref{sec:interior-ltqo} completes the proof by extending the estimate to interior intervals, passing to the infinite chain and bounding the LTQO decay.

Consider first the chain $I=ABC$ formed by the three shaded intervals in Fig.~\ref{fig:buffer-geometry}. Tracing out $B$ leaves precisely the two intervals of interest. Two errors enter the comparison of $\rho_{AC}$ with $\rho_A\otimes\rho_C$. By Section~\ref{sec:cut-estimates}, localizing each expansional near its cut costs at most $C_\beta\ee^{-\mu\ell^\gamma}$. Section~\ref{sec:buffer-clustering} then bounds the difference between the Gibbs average of their product and the product of their Gibbs averages by $C_\beta f_\beta(\ell)$.

\begin{proposition}[Mixing across an interval]\label{prop:long-mixing}
Fix a spin chain of local dimension $d<\infty$ with uniformly bounded on-site terms and pair interactions satisfying $\|h_{ij}\|\le J_0\ee^{-a|i-j|^\gamma}$ for some $a,J_0>0$ and $0<\gamma\le1$.
Fix $\beta>0$ and, if $0<\gamma<1$, assume $\beta<\beta_{\rm hot}$ as in~\eqref{eq:hot}.
There exists a constant $C_\beta^{\mathrm{mix}}\in(0,\infty)$, depending only on $\beta$, $d$ and the interaction bounds, such that the following holds for every integer $\ell\ge1$.
For every finite interval $I=ABC$ partitioned into three consecutive intervals with $|B|\ge3\ell$, the marginals of its Gibbs state $\rho^I$ satisfy
\begin{equation}\label{eq:upper}
 \big\|(\rho_A\otimes\rho_C)^{-1}\rho_{AC}-\one\big\|
 \le C_\beta^{\mathrm{mix}}\big[\ee^{-\mu\ell^\gamma}+f_\beta(\ell)\big].
\end{equation}
Here $\mu=a/2$ and $f_\beta$ is defined in~\eqref{eq:buffer-input}. 
\end{proposition}

\begin{proof}
We follow the factorization argument of~\cite[Prop.~8.1]{BCPH} for finite-range chains and the localization of expansionals used to prove the short-range mixing bound in~\cite[Lem.~6.4 and Thm.~6.5]{Strong}.
Fix an inverse temperature $\beta>0$ if $\gamma=1$, or $0<\beta<\beta_{\rm hot}$ if $0<\gamma<1$. Since $\beta$ is fixed throughout the proof, we write $E_{X,Y}\coloneqq E_{X,Y}(\beta)$.

We first express the Gibbs operator on $ABC$ in terms of those on the three separate intervals. Cutting at $AB|C$ and then at $A|B$ gives
\[
 E_{A,B}^\dagger E_{AB,C}^\dagger
 =\ee^{\beta(H_A+H_B+H_C)}\ee^{-\beta H_{ABC}}.
\]
The ratio of the coupled and uncoupled partition functions is
\[
 \lambda_{ABC}\coloneqq\frac{Z_{ABC}}{Z_AZ_BZ_C}
 =\mathbb E_A\mathbb E_C\mathbb E_B(E_{A,B}^\dagger E_{AB,C}^\dagger).
\]
Taking the partial Gibbs averages of the product of expansionals yields the following identities for the joint and individual marginals,
\[
 \begin{aligned}
 \lambda_{ABC}\rho_{AC}&=(\rho^A\otimes\rho^C)\,\mathbb E_B(E_{A,B}^\dagger E_{AB,C}^\dagger),\\
 \lambda_{ABC}\rho_A&=\rho^A\,\mathbb E_C\mathbb E_B(E_{A,B}^\dagger E_{AB,C}^\dagger),\\
 \lambda_{ABC}\rho_C&=\rho^C\,\mathbb E_A\mathbb E_B(E_{A,B}^\dagger E_{AB,C}^\dagger).
 \end{aligned}
\]
To control the inverses of the partial averages in the last two lines, we compute $\rho_A$ from the single cut $A|BC$ and $\rho_C$ from $AB|C$. This gives
\begin{equation}\label{eq:trace-factors}
 \begin{aligned}
 \mathbb E_C\mathbb E_B(E_{A,B}^\dagger E_{AB,C}^\dagger)
 &=\frac{Z_{BC}}{Z_BZ_C}\mathbb E_{BC}(E_{A,BC}^\dagger),\\
 \mathbb E_A\mathbb E_B(E_{A,B}^\dagger E_{AB,C}^\dagger)
 &=\frac{Z_{AB}}{Z_AZ_B}\mathbb E_{AB}(E_{AB,C}^\dagger).
 \end{aligned}
\end{equation}
Substituting these expressions gives the factorization of~\cite[Eqs.~(37)--(38)]{BCPH},
\begin{equation}\label{eq:factor}
 \begin{aligned}
 (\rho_A\otimes\rho_C)^{-1}\rho_{AC}
 &=\frac{Z_{ABC}Z_B}{Z_{AB}Z_{BC}}
   \Big([\mathbb E_{BC}(E_{A,BC}^\dagger)]^{-1}
   \otimes[\mathbb E_{AB}(E_{AB,C}^\dagger)]^{-1}\Big)\mathbb E_B(E_{A,B}^\dagger E_{AB,C}^\dagger).
 \end{aligned}
\end{equation}
Next, for adjacent intervals $X,Y$, we have
\begin{equation}\label{eq:partition-ratio-bound}
 \left|\log\frac{Z_{XY}}{Z_X Z_Y}\right|
 \le \beta\|H_{XY}-H_X-H_Y\| \le \beta B_* .
\end{equation}
Applying the partition-function estimate~\eqref{eq:partition-ratio-bound} and the inverse bound~\eqref{eq:partial-inverse} of Lemma~\ref{lem:boundary} to the identities in~\eqref{eq:trace-factors} gives the uniform bound
\begin{equation}\label{eq:inverse-factors}
 \max_{Y\in\{A,C\}}
 \big\|[\mathbb E_Y\mathbb E_B(E_{A,B}^\dagger E_{AB,C}^\dagger)]^{-1}\big\|\le C_\beta .
\end{equation}

The last factor in~\eqref{eq:factor}, $\mathbb E_B(E_{A,B}^\dagger E_{AB,C}^\dagger)$, is an operator on $AC$ obtained by tracing over $B$ in its isolated Gibbs state $\rho^B$. We estimate how closely it factorizes into an operator on $A$ and one on $C$.
Write $B=B_1B_2B_3$ with $|B_1|=|B_3|=\ell$, as in Fig.~\ref{fig:buffer-splitting}. Since $|B|\ge3\ell$, the middle interval has $|B_2|=|B|-2\ell\ge\ell$ sites.

At the left cut, $E_{A,B}^\dagger$ and $E_{A,B_1}^\dagger$ have the same truncation to the nearest $\ell$ sites on each side. The same holds for $E_{AB,C}^\dagger$ and $E_{B_3,C}^\dagger$ at the right cut. Thus~\eqref{eq:cut-local} bounds the error from localizing the two expansionals. Their supports are now separated by $B_2$, so Lemma~\ref{lem:two-cut-cov} bounds the error from averaging them separately. Together these estimates give
\begin{align}
 \big\|\mathbb E_B(E_{A,B}^\dagger E_{AB,C}^\dagger)
       -\mathbb E_B(E_{A,B_1}^\dagger)\otimes\mathbb E_B(E_{B_3,C}^\dagger)\big\|
 &\le \big\|\mathbb E_B(E_{A,B}^\dagger E_{AB,C}^\dagger)
       -\mathbb E_B(E_{A,B_1}^\dagger E_{B_3,C}^\dagger)\big\|\notag\\
 &\qquad{}+\big\|\mathbb E_B(E_{A,B_1}^\dagger E_{B_3,C}^\dagger)
       -\mathbb E_B(E_{A,B_1}^\dagger)\otimes\mathbb E_B(E_{B_3,C}^\dagger)\big\|\notag\\
 &\quad\le C_\beta\ee^{-\mu\ell^\gamma}
       + f_\beta(\ell)\|E_{A,B_1}^\dagger\|_{2\log d}\|E_{B_3,C}^\dagger\|\notag\\
 &\quad
 \le C'_\beta\big[\ee^{-\mu\ell^\gamma}+f_\beta(\ell)\big].
 \label{eq:cut-product}
\end{align}
Here $\|\cdot\|_{2\log d}$ is the weighted norm of Section~\ref{sec:cut-estimates} at $w=2\log d$, where $d$ is the dimension of one spin. In Lemma~\ref{lem:two-cut-cov}, a term of $E_{A,B_1}^\dagger$ supported on $S$ is expanded in the $d^{2|S\cap A|}$ matrix units on $S\cap A$. The weight $\ee^{w|S|}=d^{2|S|}$ bounds this count. For $E_{B_3,C}^\dagger$ the proof takes a single matrix element on $C$ at a time, so its operator norm suffices.

The finite-range proof uses \emph{local indistinguishability} to bound the change $|\omega_{BC}(O)-\omega_B(O)|$ for an observable $O$ supported on $B_1$, far from $C$~\cite{BCPH}. Here the joint and separate averages in~\eqref{eq:cut-product} all use the same Gibbs state $\rho^B$. To compare the resulting tensor product with the actual marginals, define for $S\in\mathcal A_{AC}$
\[
 \mathcal D(S)\coloneqq
 (\mathbb E_A\mathbb E_C S)\,S-(\mathbb E_C S)\otimes(\mathbb E_A S).
\]
For $S=P\otimes Q$, both terms equal $\omega_A(P)\omega_C(Q)P\otimes Q$.
In particular, $\mathcal D\big(\mathbb E_B(E_{A,B_1}^\dagger)\otimes\mathbb E_B(E_{B_3,C}^\dagger)\big)=0$. For any $S,S'\in\mathcal A_{AC}$, subtracting each product one factor at a time and using contractivity of the partial expectations gives
\[
 \|\mathcal D(S)-\mathcal D(S')\|
 \le 2(\|S\|+\|S'\|)\|S-S'\|.
\]
Apply this inequality to $S=\mathbb E_B(E_{A,B}^\dagger E_{AB,C}^\dagger)$ and $S'=\mathbb E_B(E_{A,B_1}^\dagger)\otimes\mathbb E_B(E_{B_3,C}^\dagger)$. By contractivity of $\mathbb E_B$ and~\eqref{eq:cut-local} at $w=0$, we have $\max\{\|S\|,\|S'\|\}\le C_{\beta,0}^2$.

Using the marginal identities and $\lambda_{ABC}=\mathbb E_A\mathbb E_C\mathbb E_B(E_{A,B}^\dagger E_{AB,C}^\dagger)$, we obtain
\[
 \begin{aligned}
 &(\rho_A\otimes\rho_C)^{-1}\rho_{AC}-\one\\
 &\quad=(\rho_A\otimes\rho_C)^{-1}(\rho_{AC}-\rho_A\otimes\rho_C)\\
 &\quad=\lambda_{ABC}^{-2}(\rho_A\otimes\rho_C)^{-1}(\rho^A\otimes\rho^C)
   \Big[\lambda_{ABC}\,\mathbb E_B(E_{A,B}^\dagger E_{AB,C}^\dagger)-\mathbb E_C\mathbb E_B(E_{A,B}^\dagger E_{AB,C}^\dagger)
   \otimes\mathbb E_A\mathbb E_B(E_{A,B}^\dagger E_{AB,C}^\dagger)\Big]\\
 &\quad=\Big([\mathbb E_C\mathbb E_B(E_{A,B}^\dagger E_{AB,C}^\dagger)]^{-1}
   \otimes[\mathbb E_A\mathbb E_B(E_{A,B}^\dagger E_{AB,C}^\dagger)]^{-1}\Big)
   \,\mathcal D\big(\mathbb E_B(E_{A,B}^\dagger E_{AB,C}^\dagger)\big).
 \end{aligned}
\]
By~\eqref{eq:inverse-factors}, each inverse factor has norm at most $C_\beta$. Since $\mathcal D(S')=0$, taking operator norms and applying~\eqref{eq:cut-product} gives
\[
 \begin{aligned}
 \big\|(\rho_A\otimes\rho_C)^{-1}\rho_{AC}-\one\big\|
 &\le C_\beta^2\,\|\mathcal D(S)-\mathcal D(S')\|\\
 &\le 2C_\beta^2(\|S\|+\|S'\|)\,\|S-S'\|\\
 &\le 4C_\beta^2 C_{\beta,0}^2 C'_\beta
       \big[\ee^{-\mu\ell^\gamma}+f_\beta(\ell)\big].
 \end{aligned}
\]
Thus we may take $C_\beta^{\mathrm{mix}}\coloneqq 4C_\beta^2 C_{\beta,0}^2 C'_\beta$ in~\eqref{eq:upper}. This concludes the proof.
\end{proof}

\subsection{Extension to the infinite chain and LTQO}\label{sec:interior-ltqo}

We now extend the mixing bound proved in the previous section for a finite chain $I=ABC$ to the Gibbs state on the infinite chain $\mathbb Z$. Our argument is inspired by~\cite[Sec.~6]{BCPH}.

Throughout this section we fix $\beta>0$, with $\beta<\beta_{\rm hot}$ if $0<\gamma<1$, as in Proposition~\ref{prop:long-mixing}. We suppress $\beta$ in the notation, writing in particular $E_{X,Y}\coloneqq E_{X,Y}(\beta)$. All constants below may depend on this choice.

\begin{figure}[!htb]
\centering
\includegraphics[width=.78\linewidth]{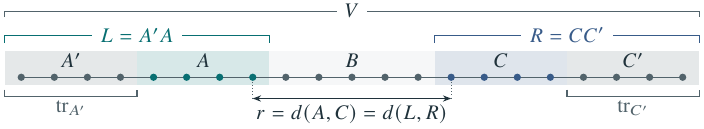}
\caption{The exterior intervals $A'$ and $C'$ grow as $V\uparrow\mathbb Z$, with $I=ABC$ fixed. Tracing out $B$ gives $\rho_{LR}=\operatorname{tr}_B\rho^V$, and tracing out $A'$ and $C'$ gives $\rho_{AC}=\operatorname{tr}_{A'C'}\rho_{LR}$.}
\label{fig:interior-intervals}
\end{figure}

Extend $I=ABC$ by adjoining $A'$ immediately to the left of $A$ and $C'$ immediately to the right of $C$, so that $V=A'ABCC'$ (Fig.~\ref{fig:interior-intervals}). The finite-volume bound is uniform in the lengths of $A'$ and $C'$, either of which may be zero. Put $L\coloneqq A'A$, $R\coloneqq CC'$ and $\rho_S\coloneqq\operatorname{tr}_{V\setminus S}\rho^V$. Proposition~\ref{prop:long-mixing} applies to $V=LBR$, with $d(L,R)=d(A,C)$.

To trace out $A'$ and $C'$, introduce
\[
 K_L\coloneqq\rho_L(\rho^{A'}\otimes\rho_A)^{-1},\qquad
 K_R\coloneqq\rho_R(\rho_C\otimes\rho^{C'})^{-1}.
\]
By construction, $\mathbb E_{A'}(K_L)=\one_A$ and $\mathbb E_{C'}(K_R)=\one_C$. Multiplying by $K_L\otimes K_R$ on the right cancels the two inverse marginals on $L$ and $R$. Taking the partial Gibbs averages gives
\[
 \rho_{AC}(\rho_A\otimes\rho_C)^{-1}-\one
 =\mathbb E_{A'}\mathbb E_{C'}\!\left[
   \big(\rho_{LR}(\rho_L\otimes\rho_R)^{-1}-\one\big)(K_L\otimes K_R)\right].
\]

We estimate $K_L$ using the partition $A'|A|BCC'$. Set $G\coloneqq E_{A'A,BCC'}E_{A',A}$ and $\lambda_{A',A,BCC'}\coloneqq Z_V/(Z_{A'}Z_A Z_{BCC'})$. The identity
\[
 \lambda_{A',A,BCC'}\rho^V=G(\rho^{A'}\otimes\rho^A\otimes\rho^{BCC'})
\]
gives, on tracing out $BCC'$ and then $A'$,
\[
 \lambda_{A',A,BCC'}\rho_L=\mathbb E_{BCC'}(G)(\rho^{A'}\otimes\rho^A),\qquad
 \lambda_{A',A,BCC'}\rho_A=\mathbb E_{A'}\mathbb E_{BCC'}(G)\,\rho^A.
\]
In $K_L=\rho_L\big((\rho^{A'})^{-1}\otimes\rho_A^{-1}\big)$, we use the first identity for $\rho_L$ and invert the second to obtain $\rho_A^{-1}$. The factors $\lambda_{A',A,BCC'}$ cancel, giving
\[
 \begin{aligned}
 K_L
 &=\mathbb E_{BCC'}(G)(\rho^{A'}\otimes\rho^A)
   \big((\rho^{A'})^{-1}\otimes(\rho^A)^{-1}[\mathbb E_{A'}\mathbb E_{BCC'}(G)]^{-1}\big)\\
 &=\mathbb E_{BCC'}(G)\big(\one_{A'}\otimes[\mathbb E_{A'}\mathbb E_{BCC'}(G)]^{-1}\big).
 \end{aligned}
\]
Taking norms gives $\|K_L\|\le C_0^2 C_{\rm inv}$, where $C_0$ and $C_{\rm inv}$ are the constants in~\eqref{eq:cut-local} at $w=0$ and in~\eqref{eq:partial-inverse}, respectively.
The same estimate for $K_R$ follows from the partition $A'AB|C|C'$. By contractivity of the partial Gibbs averages and invariance of the operator norm under adjoints, Proposition~\ref{prop:long-mixing} now gives, for $|B|\ge3\ell$,
\[
 \begin{aligned}
 \big\|\rho_{AC}(\rho_A\otimes\rho_C)^{-1}-\one\big\|
 &\le \|K_L\|\,\|K_R\|\,
       \big\|(\rho_L\otimes\rho_R)^{-1}\rho_{LR}-\one\big\|\\
 &\le K'\big[\ee^{-\mu\ell^\gamma}+f(\ell)\big].
 \end{aligned}
\]
For $|B|<3$, \eqref{eq:factor}, \eqref{eq:partition-ratio-bound} and Lemma~\ref{lem:boundary} give a uniform bound in the first line.

To take $V\uparrow\mathbb Z$, keep $I=ABC$ fixed and let $|A'|$ and $|C'|$ both tend to infinity at arbitrary relative rates. Local convergence of the Gibbs states gives norm convergence of the marginals on $A$, $C$ and $AC$. Since $L$ and $R$ grow with $V$, we use this convergence for the restriction of $\rho_{LR}$ to $AC$, namely $\operatorname{tr}_{A'C'}\rho_{LR}=\rho_{AC}$. To pass to the inverses of $\rho_A$ and $\rho_C$, observe that taking the trace in the identity for $\lambda_{A',A,BCC'}\rho^V$ gives $\lambda_{A',A,BCC'}\le\|G\|\le C_0^2$. Hence
\[
 \|\rho_A^{-1}\|
 =\lambda_{A',A,BCC'}\big\|(\rho^A)^{-1}[\mathbb E_{A'}\mathbb E_{BCC'}(G)]^{-1}\big\|
 \le C_0^2 C_{\rm inv}\,\|(\rho^A)^{-1}\|.
\]
This is uniform in $V$ for fixed $A$, and the same holds for $C$. The limiting marginals are therefore invertible, and the finite-volume estimate passes to the limit. For $d(A,C)\ge r\ge4$, take $\ell\coloneqq\lfloor(r-1)/3\rfloor$. Substituting~\eqref{eq:scalar-rates} and taking the supremum over $A,C$ in~\eqref{eq:mixing-cond} gives
\[
 \MC(r)\le K
 \begin{cases}
 \ee^{-cr}, & \gamma=1,\ \text{translation invariant},\\
 \exp[-c r^{\gamma/(1+\gamma)}], & 0<\gamma<1.
 \end{cases}
\]
For pairs at distance $1$, $2$ or $3$, the buffer has $|B|=d(A,C)-1<3$. Both decay factors are at least $\ee^{-3c}$ at these distances, so we choose $K$ large enough that $K\ee^{-3c}$ bounds the mixing norm for $|B|<3$. The estimates then hold for every $r\ge1$.

For $0<\gamma<1$, the stretched-exponential estimate holds whenever $\beta<\beta_{\rm hot}$ by~\eqref{eq:hot}. Since $\beta=1/T$, this gives the high-temperature bound in Main result~\ref{thm:stretch} for $T>T_{\rm high}$ with $T_{\rm high}\coloneqq1/\beta_{\rm hot}$.

It remains to bound the LTQO decay. Let $\rho_A,\rho_C,\rho_{AC}$ now denote the marginals of the infinite-volume Gibbs state $\omega$ and set
\[
 D_{AC}\coloneqq(\rho_A\otimes\rho_C)^{-1/2}\rho_{AC}
                  (\rho_A\otimes\rho_C)^{-1/2}-\one .
\]
For $P>0$ and $Q=Q^*$, Proposition~IX.1.1 of~\cite{Bhatia} gives
$\|P^{1/2}QP^{1/2}-\one\|\le\|QP-\one\|$.
Taking $P=(\rho_A\otimes\rho_C)^{-1}$ and $Q=\rho_{AC}$, we obtain
\[
 \|D_{AC}\|\le\|\rho_{AC}(\rho_A\otimes\rho_C)^{-1}-\one\|
 \le\MC(d(A,C)),
\]
where the last inequality follows from~\eqref{eq:mixing-cond}.
Since $D_{AC}$ is self-adjoint, conjugating $-\|D_{AC}\|\one\le D_{AC}\le\|D_{AC}\|\one$ by $(\rho_A\otimes\rho_C)^{1/2}$ gives
\[
 -\|D_{AC}\|(\rho_A\otimes\rho_C)\le \rho_{AC}-\rho_A\otimes\rho_C
 \le \|D_{AC}\|(\rho_A\otimes\rho_C).
\]
Let $F_C\in\mathcal A_C$, $0\le F_C\le\one_C$, be the effect representing one outcome of a two-outcome measurement on $C$. Its probability in the Gibbs state is $\omega(F_C)=\Tr(\rho_C F_C)$. For any $O_A\in\mathcal A_A$ with $O_A\ge0$, taking the trace against $O_A\otimes F_C$ yields
\[
 |\Cov_{\omega}(O_A,F_C)|
 \le\|D_{AC}\|\,\omega(O_A)\omega(F_C).
\]
The complementary outcome $\one-F_C$ has the opposite covariance. Applying the same bound to both outcomes and dividing by $\omega(O_A)>0$ gives
\begin{equation}\label{eq:implication}
 |\omega(F_C\mid O_A)-\omega(F_C)|
 \le\|D_{AC}\|\min\{\omega(F_C),1-\omega(F_C)\}
 \le\tfrac12\MC(d(A,C)).
\end{equation}
The two outcome probabilities sum to one, so their minimum is at most $1/2$. The last inequality then follows from $\|D_{AC}\|\le\MC(d(A,C))$ proved above.

To recover the normalization in~\eqref{def:ltqo-decay}, fix $O_A\ge0$ with $\omega(O_A)>0$ and set
\[
 \Delta_C\coloneqq
 \frac{\operatorname{tr}_A\!\big[(O_A\otimes\one_C)\rho_{AC}\big]}
      {\omega(O_A)}-\rho_C .
\]
Then $\Tr(\Delta_C O_C)=\omega(O_C\mid O_A)-\omega(O_C)$ for every $O_C\in\mathcal A_C$.
Taking $O_C=\one_C$ gives $\Tr\Delta_C=0$, so the duality of Schatten norms yields
\[
 \sup_{\|O_C\|\le1}|\Tr(\Delta_C O_C)|
 =\|\Delta_C\|_1
 =2\sup_{0\le F_C\le\one}|\Tr(\Delta_C F_C)|.
\]
Thus $\lambda(r)/2$ is the supremum of the absolute change in an outcome probability on $C$ when we condition on $A$ at distance at least $r$. Taking the supremum in~\eqref{eq:implication} gives $\lambda(r)\le\MC(r)$. For the first inequality in \eqref{eq:sepcorr}, we apply \eqref{eq:LTQO-2} to
the spectral projections of a unitary $O_A$ and sum using that their probabilities add to one. The bound then extends to
every contraction $O_A$ by convexity, since each is a convex combination of unitaries. In Appendix~\ref{app:witness}, we estimate this probability change for the outcome $Q_r$ conditioned on $P_r$.


\section{Low-temperature failure of LTQO and of the mixing condition}\label{app:witness}

We prove Main result~\ref{thm:witness} by comparing the probability of finding no blanks in an interval before and after observing a certain spin pattern in a distant interval. For completeness, we recall the Hamiltonian and the two measurements shown in Fig.~\ref{fig:geometry}c. We use the Gibbs expectations $\omega_V$ and $\omega$ of Appendix~\ref{app:upper} for finite intervals $V$ and their thermodynamic limit, respectively, and write $\rho_S$ for the marginal of $\omega$ on $S$.

We fix $0<\gamma<1$ throughout the proof. At each site the basis states $|0\rangle$ and $|1\rangle$ represent an empty and an occupied working spin, respectively, while $|b\rangle$ is a blank and $|f\rangle$ an emitter.
Write $\Pi^\alpha\coloneqq|\alpha\rangle\langle\alpha|$ for $\alpha\in\{0,1,b,f\}$ and $X\coloneqq|0\rangle\langle1|+|1\rangle\langle0|$ for the working-spin flip. Subscripts specify the sites on which these operators act. For $i<j$ the pair interaction is
\begin{equation}\label{eq:interaction}
 \Phi_{ij}\coloneqq \ee^{-(j-i)^\gamma}\Pi_i^1X_j+\ee^{-(j-i)}X_i\Pi_j^f.
\end{equation}
On a given finite interval $V\subset\mathbb Z$, we write $H_V$ for the open-chain Hamiltonian $H_V^{(\gamma)}$ associated with~\eqref{eq:H},
\begin{equation}\label{eq:Hamiltonian}
  H_V\coloneqq-\!\sum_{\substack{i,j\in V\\i<j}}\Phi_{ij}.
\end{equation}

\begin{figure}[!htb]
\centering
\includegraphics[width=.90\linewidth]{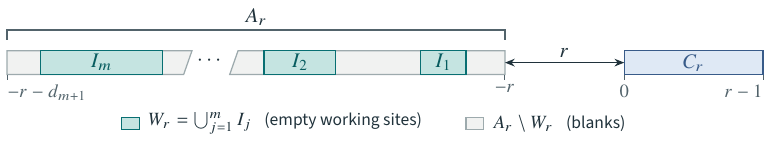}
\caption{The measured intervals $A_r$ and $C_r$ are at distance $r$. The highlighted intervals $I_j$ form $W_r$. The projector $P_r=1$ fixes $0$ on $W_r$ and $b$ on $A_r\setminus W_r$, while the projector $Q_r=1$ allows any sequence in $\{0,1,f\}^{C_r}$.}
\label{fig:overall}
\end{figure}

For an integer $r\ge1$, we choose two intervals at distance $r$, as in Section~\ref{sec:low-temperature}. Define $m\coloneqq\lceil\ee^{3r}\rceil$, $d_1\coloneqq2^{\lceil\log_2(8(r+1))\rceil}$ and $d_{j+1}\coloneqq 2^{d_j}$, and set
\begin{equation}\label{eq:intervals}
 \begin{aligned}
 A_r&\coloneqq[-r-d_{m+1},-r], & C_r&\coloneqq[0,r-1],\\
 I_j&\coloneqq[-r-2d_j,-r-d_j-2], & W_r&\coloneqq\bigcup_{j=1}^m I_j .
 \end{aligned}
\end{equation}
Thus $C_r$ has $r$ sites, $d(A_r,C_r)=r$, and each $I_j\subset A_r$ consists of $d_j-1$ consecutive sites. On $A_r$ we select empty working spins on subintervals $W_r$ and blank states on $A_r\setminus W_r$ in-between them. On $C_r$ the measurement tests whether every site is free of blanks. The corresponding projectors from~\eqref{eq:projectors} are
\begin{equation}\label{eq:tests}
 P_r\coloneqq\prod_{i\in W_r}\Pi_i^0\!\prod_{i\in A_r\setminus W_r}\Pi_i^b,
 \qquad Q_r\coloneqq\prod_{i\in C_r}(\one-\Pi_i^b).
\end{equation}
Figure~\ref{fig:overall} highlights the intervals $I_j$ that make up $W_r$.

The equilibrium probability of finding no blank in $C_r$ is $\omega(Q_r)$. Given that the measurement on $A_r$ yields the pattern associated to $P_r=1$, the probability of finding no blank in $C_r$ is $\omega(Q_r\mid P_r)=\omega(P_rQ_r)/\omega(P_r)$. The absolute difference between these probabilities is the left-hand side of~\eqref{eq:implication} with $O_A=P_r$ and $F_C=Q_r$. 
In equilibrium, since no term in the interactions contains $\vert b \rangle$, even after finding no blank within the first $k<r$ sites of $C_r$, the probability of finding one at the next site is bounded below \emph{independently} of $k$ and $r$. Iterating over the $r$ sites thus makes $\omega(Q_r)$ exponentially small. However, when conditioning on $P_r$, that outcome becomes almost certain when the inverse temperature exceeds a value $\beta_{\text{low}}$ determined in Prop.~\ref{prop:rate}.


\begin{appendixtheorem}[Low-temperature conditional probabilities]\label{thm:main}
\leavevmode\newline
For every $\beta>0$ there is $\delta_{\beta,\gamma}>0$ such that
$\omega(Q_r)\le(1-\delta_{\beta,\gamma})^r$ for all $r\ge1$. For $0<T<T_{\rm low}:=1/\beta_{\text{low}}$, there is $b_{\beta,\gamma}>0$ such that, for all sufficiently large $r$,
\begin{equation}\label{eq:conclusion}
 1-\omega(Q_r\mid P_r)\le\exp[-b_{\beta,\gamma}\ee^r].
\end{equation}
Consequently, $\lambda_\beta(s)=2$ and $\MC_\beta(s)=\infty$ for every $s\ge1$.
\end{appendixtheorem}

The rest of this appendix is devoted to the proof of Theorem~\ref{thm:main}. In Section~\ref{sec:equilibrium} we bound $\omega(Q_r)$. In Section~\ref{sec:rate} we define and prove the monotonicity of the \emph{return rate} $p_\gamma$ which we use in~\ref{sec:comparison}  to bound $1-\omega(Q_r\mid P_r)$ at low temperature. We combine these estimates in Section~\ref{sec:low-temperature-conclusion}.

The main idea is summarized as follows. For $V\supseteq A_r\cup C_r$, the un-normalized Gibbs weight of the outcome $P_r=1$ is
\[
 \Tr\!\big(P_r\ee^{-\beta H_V}\big)
 =\sum_{n\ge0}\frac{\beta^n}{n!}
   \sum_{\sigma:\,P_r|\sigma\rangle=|\sigma\rangle}
   \langle\sigma|(-H_V)^n|\sigma\rangle .
\]
In the spin basis, $-H_V$ has nonzero matrix elements only between configurations that differ by one working-spin flip. The diagonal matrix element of its $n$th power therefore sums the weights of sequences of $n$ flips that start and end at $\sigma$, and thus we can give bounds on the probabilities by analysing the different paths of spin configurations.

For each $i\in W_r$, the projector $P_r$ contains the factor $\Pi_i^0=|0\rangle\langle0|_i$. The spin at $i$ therefore starts and ends each contributing sequence in the empty state $|0\rangle$, but it may visit the occupied state $|1\rangle$ in between. Writing $\beta^n/n!$ as the volume of the simplex $0<t_1<\cdots<t_n<\beta$ assigns an imaginary time $t_k$ to each flip. We derive the resulting expansion below in Eq.~\eqref{eq:paths}.

The low-temperature bound in Theorem~\ref{thm:main} comes from comparing a blank with an emitter at a single site $x\in C_r$. For $i\in I_j$, an emitter at $x$ contributes $\ee^{-(x-i)}$ to the flip amplitude through the corresponding term in~\eqref{eq:interaction} and can initiate a sequence of occupations that returns the interval to its empty configuration. When $p_\gamma(\beta)>4$, we show that these returns give the pattern $P_r$ much greater Gibbs weight with an emitter at $x$ than with a blank at the same location, and thus having blanks in $C_r$ after fixing $P_r$ becomes significantly less likely. Summing the bound of Proposition~\ref{prop:comparison} on $\omega_V(\Pi_x^b\mid P_r)$ over $x\in C_r$ and taking $r$ large enough gives the double-exponential estimate~\eqref{eq:conclusion}. Thus $\omega(Q_r\mid P_r)$ approaches one while $\omega(Q_r)$ decays exponentially. Their difference tends to one and their ratio diverges, giving the LTQO and mixing conclusions of Theorem~\ref{thm:main}.

\subsection{Equilibrium probability of a blank-free interval}\label{sec:equilibrium}

Let us first estimate the probabilities of measuring $P_r$ and $Q_r$ at equilibrium. 
At each site, the blank and emitter projectors commute with $H_V$ by definition, and so does the
working-spin projector $\Pi^{\rm w}\coloneqq\Pi^0+\Pi^1$. Thus a working spin can
flip between $0$ and $1$, while blanks and emitters remains fixed along all viable paths.

If $i$ is a working
site of a configuration $\sigma$, write $\sigma^i$ for the same configuration after
flipping $i$. Its amplitude is
\begin{equation}\label{eq:flip}
 a(i,\sigma)\coloneqq-\langle\sigma^i|H_V|\sigma\rangle
 =\sum_{y<i:\,\sigma_y=1}\ee^{-(i-y)^\gamma}
  +\sum_{y>i:\,\sigma_y=f}\ee^{-(y-i)} .
\end{equation}
Fix an initial configuration $\sigma_0\in\{0,1,b,f\}^V$ at imaginary time zero.
Its entry $\sigma_0(x)$ is the state at site $x$, so
$|\sigma_0\rangle\coloneqq\bigotimes_{x\in V}|\sigma_0(x)\rangle$.
Let $[0,t]$ be the imaginary-time interval, with $t=\beta$ for the Gibbs weight.
Along a path with $n$ flips, the $k$th flip occurs at site $i_k$ at time $t_k$
and takes $\sigma_{k-1}$ to $\sigma_k\coloneqq\sigma_{k-1}^{i_k}$.
The ordered flip times range over the simplex
\[
 \Delta_n(t)\coloneqq\{(t_1,\ldots,t_n)\in\mathbb R^n:0<t_1<\cdots<t_n<t\},
 \qquad d\mathbf t\coloneqq dt_1\cdots dt_n .
\]
Its volume is $t^n/n!$, which is the coefficient of $(-H_V)^n$ in the exponential series. Hence
\begin{equation}\label{eq:paths}
 \langle\sigma_0|\ee^{-tH_V}|\sigma_0\rangle
 =\sum_{n\ge0}\ \sum_{\substack{i_1,\ldots,i_n\ {\rm working}\\\sigma_n=\sigma_0}}
 \int_{\Delta_n(t)}\prod_{k=1}^n a(i_k,\sigma_{k-1})\,d\mathbf t .
\end{equation}
The matrix element $\langle\sigma_0|\ee^{-tH_V}|\sigma_0\rangle$ is diagonal, so only paths returning to $\sigma_0$ contribute
($\sigma_n=\sigma_0$). Every term is non-negative, and the path with no flips has contribution equal to $1$.
The trace with $P_r$ inside then sums over initial configurations equal to $0$ on $W_r$ and
$b$ on $A_r\setminus W_r$. This means that the working spins in each interval $I_j$ start and end empty
and may flip at intermediate times. 

\Needspace{7\baselineskip}

Our main estimate of the equilibrium probabilities is as follows.
\begin{lemma}[Equilibrium probabilities]\label{lem:equilibrium}
Put $c_k\coloneqq\ee^{-k^\gamma}+\ee^{-k}$,
$g_\gamma\coloneqq2\sum_{k\ge1}c_k$ and
$\delta_{\beta,\gamma}\coloneqq\tfrac14\ee^{-\beta g_\gamma}$.
For every finite interval $V\supseteq A_r\cup C_r$,
\[
 \omega_V(P_r)\ge\delta_{\beta,\gamma}^{|A_r|},\qquad \delta_{\beta,\gamma}^r\le\omega_V(Q_r)\le(1-\delta_{\beta,\gamma})^r.
\]
For every finite $S$, the thermodynamic-limit marginal $\rho_S$ has strictly positive smallest eigenvalue.
In particular, $\omega(P_r),\omega(Q_r)>0$ for every $r$.
\end{lemma}

\begin{proof}
For the proof, we essentially estimate the probability of fixing or deleting a few of the sites in the chain.
Let $H_{V\setminus S}\coloneqq-\sum_{i<j,\,i,j\in V\setminus S}\Phi_{ij}$ be the Hamiltonian obtained by deleting $S$.
Since $\|\Phi_{ij}\|\le c_{j-i}$, deleting one site $x$ gives
\begin{align}
 \|H_V-\one_x\otimes H_{V\setminus\{x\}}\|
 &=\left\|\sum_{i\in V:\,i<x}\Phi_{ix}+\sum_{j\in V:\,j>x}\Phi_{xj}\right\| \notag\\
 &\le\sum_{i\in V:\,i<x}\|\Phi_{ix}\|+\sum_{j\in V:\,j>x}\|\Phi_{xj}\| \notag\\
 &\le\sum_{k\ge1}(\one_{\{x-k\in V\}}+\one_{\{x+k\in V\}})c_k
 \le g_\gamma . \label{eq:single}
\end{align}
Set $E_k\coloneqq\prod_{i=0}^{k-1}(\one-\Pi_i^b)$, with $E_0\coloneqq\one$.
For $x=k$, $E_k$ commutes with both Hamiltonians in~\eqref{eq:single}.
Let $\lambda_j$ and $\nu_j$ be the eigenvalues of $H_V$ and
$\one_x\otimes H_{V\setminus\{x\}}$, respectively, restricted to $\operatorname{ran}E_k$
and listed in increasing order with multiplicity. By~\eqref{eq:single} and the
min--max principle, $\lambda_j\ge\nu_j-g_\gamma$ for each $j$. Hence
\[
 \Tr(E_k\ee^{-\beta H_V})=\sum_j\ee^{-\beta\lambda_j}
 \le \ee^{\beta g_\gamma}\sum_j\ee^{-\beta\nu_j}.
\]
Since $E_k$ acts only outside $x$, the last sum traces over all four states at $x$.
On the blank subspace every pair touching $x$ vanishes, so $H_V$ agrees there with
$\one_x\otimes H_{V\setminus\{x\}}$. Thus
\[
 \sum_j\ee^{-\beta\nu_j}
 =\Tr\!\left(E_k(\one_x\otimes\ee^{-\beta H_{V\setminus\{x\}}})\right)
 =4\Tr(E_k\Pi_x^b\ee^{-\beta H_V}).
\]
As $E_{k+1}=E_k-E_k\Pi_k^b$, we obtain
$\omega_V(E_{k+1})\le(1-\delta_{\beta,\gamma})\omega_V(E_k)$.
Iteration from $E_0$ to $E_r=Q_r$ gives the upper bound.

To prove that $\lambda_{\min}(\rho_S)>0$, we bound the smallest eigenvalue of the marginal on $S$ uniformly over finite volumes $V\supseteq S$. Deleting the sites of $S$ in succession bounds
$\|H_V-\one_S\otimes H_{V\setminus S}\|$ by $g_\gamma|S|$. Set
$Z_{\rm ext}\coloneqq\Tr_{V\setminus S}\ee^{-\beta H_{V\setminus S}}$.
For a unit vector $\psi$ on $S$, choose an orthonormal eigenbasis $(e_j)_j$ of $H_{V\setminus S}$ and write $\psi_j\coloneqq\psi\otimes e_j$.
Jensen's inequality in $\psi_j$ and min--max for the full partition function give
\[
 \sum_j\langle\psi_j|\ee^{-\beta H_V}|\psi_j\rangle
 \ge\sum_j\ee^{-\beta\langle\psi_j|H_V|\psi_j\rangle}
 \ge\ee^{-\beta g_\gamma|S|}Z_{\rm ext},\qquad
 Z_V\le4^{|S|}\ee^{\beta g_\gamma|S|}Z_{\rm ext}.
\]
Dividing and taking the local limit gives
\begin{equation}\label{eq:faithful}
 \rho_S\ge4^{-|S|}\ee^{-2\beta g_\gamma|S|}\one_S .
\end{equation}
Now fix a measurement outcome $a_i\in\{0,b\}$ at each site $i\in S$ and take
$\psi\coloneqq\bigotimes_{i\in S}|a_i\rangle$. The projector $\prod_{i\in S}\Pi_i^{a_i}$
selects the event that every site in $S$ gives its specified outcome. Each pair meeting
$S$ has zero expectation in $\psi_j$, since $X$, $\Pi^1$ and $\Pi^f$ all have zero
diagonal entries in $|0\rangle$ and $|b\rangle$. The Jensen bound above therefore gives
\[
 \omega_V\!\left(\prod_{i\in S}\Pi_i^{a_i}\right)
 =\frac{1}{Z_V}\sum_j\langle\psi_j|\ee^{-\beta H_V}|\psi_j\rangle
 \ge\frac{Z_{\rm ext}}{Z_V}
 \ge\left(\frac{\ee^{-\beta g_\gamma}}{4}\right)^{|S|}
 =\delta_{\beta,\gamma}^{|S|}.
\]
Taking $S=A_r$, $a_i=0$ on $W_r$ and $a_i=b$ on $A_r\setminus W_r$ gives
$\prod_{i\in A_r}\Pi_i^{a_i}=P_r$ by~\eqref{eq:tests}, hence
$\omega_V(P_r)\ge\delta_{\beta,\gamma}^{|A_r|}$.
On $C_r$, the all-zero outcome is contained in the event that no site is blank.
Since $|C_r|=r$, the same estimate gives
\[
 \omega_V(Q_r)\ge\omega_V\!\left(\prod_{i\in C_r}\Pi_i^0\right)
 \ge\delta_{\beta,\gamma}^{r}.
\]
Both lower bounds are uniform in $V$, so $\omega(P_r),\omega(Q_r)>0$ after taking $V\uparrow\mathbb Z$ at fixed $r$.
\end{proof}


\subsection{The return rate \texorpdfstring{$p_\gamma$}{pγ} and the low-temperature threshold}\label{sec:rate}

In this section we define and prove an important intermediate lemma about the \emph{return rate}.
Recall that in a given configuration, a working spin is \emph{empty} if its state is $|0\rangle$ and \emph{occupied} if its state is $|1\rangle$.
Let us fix site $0$ in state $|1\rangle$ and consider the $n$ working spins at sites
$1,\ldots,n$ to its right. 

Let $E\subseteq\mathbb Z_{\le0}$ be the set of sites that are occupied to the left of the interval,
with $0\in E$. Write $J_s\coloneqq\ee^{-s^\gamma}$. The vector $v\coloneqq(v_1,\ldots,v_n)$
collects the contributions from $E$ to the flip amplitude at each working site,
$v_j\coloneqq\sum_{y\in E}J_{j-y}$. Including the contributions from occupied spins within
the interval motivates the definition of the flip operator $K_n(v)$, independent from the blank and emitter sectors. We denote the diagonal matrix element of $\ee^{tK_n(v)}$ in the all-empty configuration by $F_n(v,t)$,
\begin{equation}\label{eq:root}
 K_n(v)\coloneqq\sum_{j=1}^n\left(v_j\one+\sum_{i=1}^{j-1}J_{j-i}\Pi_i^1\right)X_j,
 \qquad F_n(v,t)\coloneqq\langle0^n|\ee^{tK_n(v)}|0^n\rangle .
\end{equation}
We call $F_n(v,t)$ the \emph{return weight}. Each sequence of $m$ flips from $0^n$ back to $0^n$ contributes $t^m/m!$ times the product of its flip amplitudes. The sequence with no flips contributes $1$.
For $E=\{0\}$ one has $v_j=J_j$, while for $E=\mathbb Z_{\le0}$ one has
$v_j=h_j\coloneqq\sum_{s\ge j}J_s$. We define $R_n(t)\coloneqq F_n(J,t)$ using the first $n$ entries of $J$. With it, we define the return rate as
\begin{equation}
p_\gamma(t)\coloneqq\lim_{n\to\infty}\frac{\log R_n(t)}{n}
\end{equation}
The main result of this section is as follows.

\Needspace{7\baselineskip}
\begin{proposition}[The low-temperature threshold]\label{prop:rate}
For $0<\gamma<1$ there is a unique $\beta_{\rm low}>0$ such that $p_\gamma(\beta_{\rm low})=4$.
For every $\beta>\beta_{\rm low}$ one has $p_\gamma(\beta)>4$.
\end{proposition}
The idea behind it is to estimate the total weight of paths that start in the empty configuration
$|0^n\rangle\coloneqq|0\rangle^{\otimes n}$ at imaginary time zero and return to it at time $t$, in a way that allows us to establish that the $n\rightarrow \infty$ is well defined and that the resulting function $p_\gamma(t)$ is monotonic and convex. This is then crucial in bounding the final conditional probability.
The proof requires some intermediate propositions.
The first is an identity between the function
$U_n(t)\coloneqq F_n(h,t)$, defined similarly to $R_n(t)$ but using the first $n$ entries of the vector $h_j$ instead of $J_j$.

\begin{proposition}[Equality of the return rates]\label{prop:limits}
For every $t\ge0$, the return weights for $R_n(t)$ and $U_n(t)$ have the same exponential rate,
\begin{equation}\label{eq:rate}
 p_\gamma(t)
=\lim_{n\to\infty}\frac{\log U_n(t)}{n}
 =\inf_{n\ge1}\frac{\log U_n(t)}{n}.
\end{equation}
\end{proposition}

\begin{proof}
We first compare the two return weights and use sub-additivity of $\log U_n(t)$ in $n$ to prove the upper bound
\[
 \limsup_{n\to\infty}\frac{\log R_n(t)}{n}
 \le \inf_{n\ge1}\frac{\log U_n(t)}{n}.
\]
Write $A_{\sigma\tau}\coloneqq\langle\sigma|A|\tau\rangle$ in the working-spin basis.
The generators in \eqref{eq:root} have nonnegative entries.
If $0\le A_{\sigma\tau}\le B_{\sigma\tau}$ for all entries, multiplication preserves
the inequality for every power, hence also for $\ee^{tA}$ and $\ee^{tB}$. In particular
$1\le R_n(t)\le U_n(t)$ since $J_j\le h_j$.

Fix $n,k\ge1$. We now prove $U_{n+k}(t)\le U_n(t)U_k(t)$, for which we compare
$K_{n+k}(h)$ on the sites $1,\ldots,n+k$ with two independent generators,
$K_n(h)$ on $I\coloneqq\{1,\ldots,n\}$ and
$K_k(h)$ on $J\coloneqq\{n+1,\ldots,n+k\}$.
The $j$th site of $J$ is site $n+j$ of the full chain.
In $K_{n+k}(h)$ its flip amplitude depends on which sites of $I$ are occupied.
In $K_k(h)$ the occupied half-line extends up to site $n$, supplying the field $h_j$ (Fig.~\ref{fig:return-comparison}).

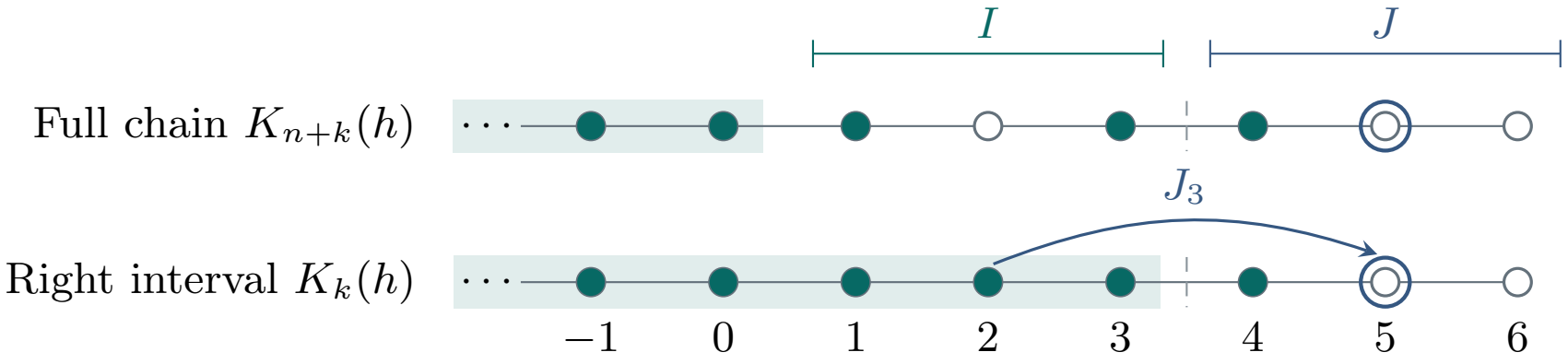
\begin{figure}[htbp]
\centering
\begin{tikzpicture}[x=.95cm,y=1cm,font=\small,>=stealth]
  \draw[|-|,proofteal] (.67,.52)--node[above] {$I$} (3.33,.52);
  \draw[|-|,proofblue] (3.67,.52)--node[above] {$J$} (6.33,.52);
  \node[anchor=east] at (-2.2,0) {Full chain $K_{n+k}(h)$};
  \node[anchor=east] at (-2.2,-1.12) {Right interval $K_k(h)$};
  \foreach \y/\last in {0/0,-1.12/3}{
    \fill[proofteal!12] (-2.04,\y-.19) rectangle (\last+.30,\y+.19);
    \draw[proofgray] (-1.53,\y)--(6,\y);
    \draw[densely dashed,proofgray!75] (3.5,\y+.18)--(3.5,\y-.18);
    \node at (-1.76,\y) {$\cdots$};
    \foreach \x in {-1,0,1,2,3,4,5,6}
      \draw[draw=proofgray,fill=white,semithick] (\x,\y) circle (2.8pt);
    \foreach \x in {-1,0,1,3,4}
      \fill[proofteal] (\x,\y) circle (2.8pt);
    \draw[proofblue,thick] (5,\y) circle (5pt);
  }
  \fill[proofteal] (2,-1.12) circle (2.8pt);
  \draw[->,proofblue,semithick] (2.04,-.99) to[bend left=20]
     node[above] {$J_3$} (4.94,-.92);
  \foreach \x in {-1,0,1,2,3,4,5,6}
    \node[below=5pt] at (\x,-1.12) {$\x$};
\end{tikzpicture}
\caption{Comparison of the flip at site $5$ (ring) for $n=k=3$. Filled circles denote occupied sites and shading marks the occupied half-line used by each generator. In the full chain, site $2$ is empty. For the right interval, the occupied half-line extends through site $3$, so site $2$ contributes an additional $J_{5-2}=J_3$ to the same flip.}
\label{fig:return-comparison}
\end{figure}

For a configuration $\sigma\in\{0,1\}^{n+k}$, let $\sigma_i$ be the occupation of site $i$.
For $1\le j\le k$, let $\sigma^{n+j}$ denote the configuration obtained from $\sigma$ by replacing $\sigma_{n+j}$ with $1-\sigma_{n+j}$ and leaving all other spins unchanged. By~\eqref{eq:root}, the amplitude for this flip is
\begin{align*}
 \langle\sigma^{n+j}|K_{n+k}(h)|\sigma\rangle
 &= h_{n+j}+\sum_{i=1}^{n}J_{n+j-i}\sigma_i
            +\sum_{a=1}^{j-1}J_{j-a}\sigma_{n+a}\\
 &\le h_j+\sum_{a=1}^{j-1}J_{j-a}\sigma_{n+a}.
\end{align*}
The inequality uses $\sigma_i\le1$ for $i\in I$ and
$h_{n+j}+\sum_{s=j}^{n+j-1}J_s=h_j$. The sum over $a<j$ comes from the
earlier sites of $J$. Thus the upper bound is the flip amplitude of $K_k(h)$ at its site $j$.
A flip at a site $i\le n$ depends only on sites to its left and already has
the amplitude of $K_n(h)$. All other matrix entries vanish on both sides. Hence
\[
 \langle\sigma|K_{n+k}(h)|\tau\rangle\le
 \langle\sigma|\big(K_n(h)\otimes\one+\one\otimes K_k(h)\big)|\tau\rangle .
\]
The entrywise comparison thus also applies to the exponentials for $t\ge0$. Since the two
summands commute, the right-hand exponential is
$\ee^{tK_n(h)}\otimes\ee^{tK_k(h)}$. Its diagonal entry in the product state $|0^{n+k}\rangle=|0^n\rangle\otimes|0^k\rangle$ factors, giving
\begin{align*}
 U_{n+k}(t)
 &= \langle 0^{n+k}|\ee^{tK_{n+k}(h)}|0^{n+k}\rangle \\
 &\le \langle 0^{n+k}|\bigl(\ee^{tK_n(h)}\otimes\ee^{tK_k(h)}\bigr)|0^{n+k}\rangle 
 = U_n(t)U_k(t).
\end{align*}
For fixed $t$, taking logarithms gives $a_{n+k}\le a_n+a_k$ for $a_n\coloneqq\log U_n(t)$. Fekete's lemma~\cite{Fekete1923} states that for every such subadditive sequence, $a_n/n$ converges to $\inf_{n\ge1}a_n/n$. Since $U_n(t)\ge1$, the limit here is finite and
\[
 q(t)\coloneqq\lim_{n\to\infty}\frac{\log U_n(t)}{n}
 =\inf_{n\ge1}\frac{\log U_n(t)}{n}.
\]

This proves that the infimum is an upper bound to $p_\gamma(t)$. 
It is also useful to show that the function $\log U_n(t)$ is Lipschitz continuous.
To prove that, consider that each row of $K_n(h)$ contains one entry for each of the $n$ possible single-spin flips. The entry for a flip at site $j$ is nonnegative and at most $h_j+\sum_{s=1}^{j-1}J_s=h_1$. Since $K_n(h)$ is symmetric, its operator norm is bounded by its largest absolute row sum, hence by $nh_1$.

Let $u_\alpha$ be an orthonormal eigenbasis of $K_n(h)$ with eigenvalues $\lambda_\alpha$. Then
\[
 U_n(t)=\sum_\alpha |\langle u_\alpha|0^n\rangle|^2\ee^{t\lambda_\alpha}.
\]
Replacing $s$ by $t$ multiplies each term in $U_n(s)$ by $\ee^{(t-s)\lambda_\alpha}$. Since $|\lambda_\alpha|\le nh_1$ and all terms are nonnegative,
\[
 \ee^{-nh_1|t-s|}U_n(s)\le U_n(t)\le \ee^{nh_1|t-s|}U_n(s).
\]
Taking logarithms gives the Lipschitz estimate
\begin{equation}\label{eq:log-U-lipschitz}
 |\log U_n(t)-\log U_n(s)|\le nh_1|t-s|,\qquad s,t\ge0.
\end{equation}
Now, to prove the equality in the final result it remains to be proven that
\[ \liminf_{N\to\infty}\frac{\log R_N(t)}{N}\ge q(t),
\]
which follows from
a lower bound of $R_n(t)$ in terms of $U_n(t)$ that becomes tight in the limit.

To approximate the occupied half-line, set $w\coloneqq\lceil N^{1-\gamma/2}\rceil$ and let $\eta_i\coloneqq 1^i0^{N-i}$ for $0\le i\le w$. Take $N$ large enough that $w<N$ and $2/N<t$. We use $t=1/N+(t-2/N)+1/N$ and insert the working-spin basis between the three factors. Retaining just $\sigma=\tau=\eta_w$ gives
\begin{align*}
 R_N(t)
 &=\langle\eta_0|\ee^{K_N(J)/N}\,\ee^{(t-2/N)K_N(J)}\,\ee^{K_N(J)/N}|\eta_0\rangle\\
 &=\sum_{\sigma,\tau\in\{0,1\}^N}
   \langle\eta_0|\ee^{K_N(J)/N}|\sigma\rangle
   \langle\sigma|\ee^{(t-2/N)K_N(J)}|\tau\rangle
   \langle\tau|\ee^{K_N(J)/N}|\eta_0\rangle\\
 &\ge \big|\langle\eta_w|\ee^{K_N(J)/N}|\eta_0\rangle\big|^2
       \langle\eta_w|\ee^{(t-2/N)K_N(J)}|\eta_w\rangle .
\end{align*}
To bound the outer matrix element, consider the sequence $\eta_0,\eta_1,\ldots,\eta_w$. At the $i$th flip, sites $0,\ldots,i-1$ are all in state $|1\rangle$, including the fixed site $0$. Thus $\langle\eta_i|K_N(J)|\eta_{i-1}\rangle=\sum_{s=1}^i J_s\ge J_1$. Keeping the term of order $w$ in the exponential and then this sequence in the matrix power gives
\[
 \langle\eta_w|\ee^{K_N(J)/N}|\eta_0\rangle
 \ge \frac{\langle\eta_w|K_N(J)^w|\eta_0\rangle}{N^w w!}
 \ge \frac{1}{N^w w!}\prod_{i=1}^w\langle\eta_i|K_N(J)|\eta_{i-1}\rangle
 \ge b_N ,
\]
where $b_N\coloneqq (J_1/N)^w/w!$. Since $w!\le w^w$,
\[
 0\le \frac{-\log b_N}{N}\le\frac{w}{N}\log\frac{Nw}{J_1}
 =O\!\left(N^{-\gamma/2}\log N\right)\longrightarrow0.
\]

For the middle factor, restrict the sum in each matrix power to intermediate configurations $1^w\sigma$, where $\sigma\in\{0,1\}^{N-w}$. The field at site $w+j$ from sites $0,\ldots,w$ is $v_j\coloneqq\sum_{i=0}^w J_{w+j-i}=h_j-h_{j+w+1}$ (Fig.~\ref{fig:occupied-sites}). By~\eqref{eq:root},
\[
 \langle 1^w\sigma|K_N(J)|1^w\tau\rangle
 =\langle\sigma|K_{N-w}(v)|\tau\rangle
 \qquad(\sigma,\tau\in\{0,1\}^{N-w}).
\]
In particular, the paths of length $m$ that keep sites $1,\ldots,w$ fixed give precisely the right-hand side of
\[
 \langle\eta_w|K_N(J)^m|\eta_w\rangle
 \ge \langle 0^{N-w}|K_{N-w}(v)^m|0^{N-w}\rangle .
\]
All other paths have nonnegative weight. Multiplying by $(t-2/N)^m/m!$ and summing over $m\ge0$ bounds the middle factor from below by $F_{N-w}(v,t-2/N)$. With the two outer factors this gives
\[
 R_N(t)\ge b_N^2 F_{N-w}(v,t-2/N).
\]

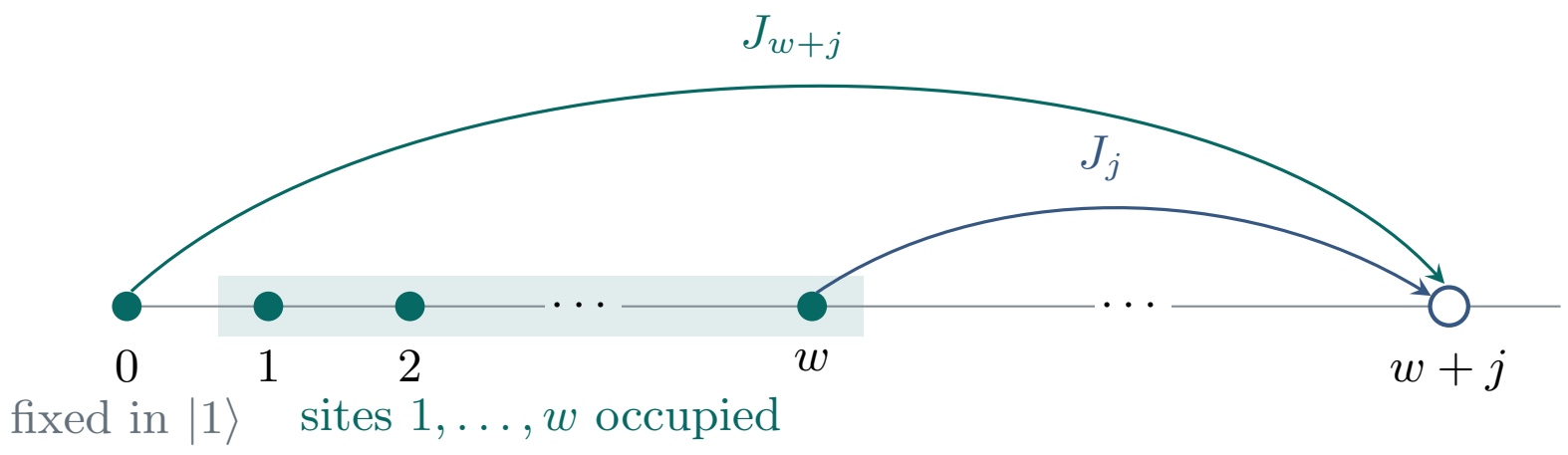
\begin{figure}[htbp]
\centering
\begin{tikzpicture}[x=1cm,y=1cm,font=\small,>=stealth]
 \fill[proofteal!12] (.61,-.20) rectangle (4.89,.20);
 \draw[proofgray!80] (0,0)--(9.52,0);
 \node[fill=proofteal!12,inner sep=1pt] at (3.03,0) {$\cdots$};
 \node[fill=white,inner sep=1pt] at (6.68,0) {$\cdots$};
 \foreach \x/\lab in {0/0,.94/1,1.88/2,4.55/w}{
   \fill[proofteal] (\x,0) circle (2.8pt);
   \node[below=5pt] at (\x,0) {$\lab$};
 }
 \draw[proofblue,thick,fill=white] (8.78,0) circle (3.6pt);
 \node[below=5pt] at (8.78,0) {$w+j$};
 \draw[->,proofteal,semithick] (.03,.10)
   .. controls (2.0,1.90) and (7.15,1.90) ..
   node[pos=.49,above=2pt] {$J_{w+j}$} (8.75,.15);
 \draw[->,proofblue,semithick] (4.58,.09)
   .. controls (5.68,.84) and (7.40,.84) ..
   node[pos=.48,above=2pt] {$J_j$} (8.66,.07);
 \node[below,text=proofgray] at (0,-.49) {fixed in $|1\rangle$};
 \node[below,text=proofteal] at (2.75,-.49) {sites $1,\ldots,w$ occupied};
\end{tikzpicture}
\caption{The arrows show the contributions from the fixed spin at site $0$ and the occupied spin at site $w$. Summing over sites $0,\ldots,w$ gives the field $\sum_{s=j}^{j+w}J_s=h_j-h_{j+w+1}$ at site $w+j$.}
\label{fig:occupied-sites}
\end{figure}

We now bound the field missing at site $w+j$ relative to the half-line field $h_j$. In each block $\ell k\le s<(\ell+1)k$ we have $J_s\le J_{\ell k}$, so for $k\ge1$,
\begin{equation}\label{eq:tail}
 J_k\le h_k
 =\sum_{\ell\ge1}\sum_{s=\ell k}^{(\ell+1)k-1}J_s
 \le kJ_k\sum_{\ell\ge1}\ee^{-k^\gamma(\ell^\gamma-1)}
 \le C_\gamma k J_k ,
\end{equation}
where $C_\gamma\coloneqq\sum_{\ell\ge1}\ee^{1-\ell^\gamma}<\infty$. The last inequality uses $k^\gamma\ge1$. For $1\le j\le N-w$, the derivative $\gamma x^{\gamma-1}$ is decreasing and $j+w\le N$, so
\[
 (j+w)^\gamma-j^\gamma
 =\int_j^{j+w}\gamma x^{\gamma-1}\,dx
 \ge\gamma wN^{\gamma-1}\ge\gamma N^{\gamma/2}.
\]
Applying~\eqref{eq:tail} to the numerator and denominator now gives the uniform bound
\[
 \varepsilon_N\coloneqq\max_{1\le j\le N-w}\frac{h_{j+w+1}}{h_j}
 \le C_\gamma(N+1)\max_{1\le j\le N-w}\frac{J_{j+w+1}}{J_j}
 \le C_\gamma(N+1)\ee^{-\gamma N^{\gamma/2}}\longrightarrow0 .
\]
Since $v_j\ge(1-\varepsilon_N)h_j$ and the contributions from sites $w+1,\ldots,w+j-1$ are nonnegative, every single-spin flip satisfies
\[
 v_j+\sum_{i=1}^{j-1}J_{j-i}\sigma_i
 \ge (1-\varepsilon_N)\left(h_j+\sum_{i=1}^{j-1}J_{j-i}\sigma_i\right).
\]
All other entries of both generators vanish. For every $m\ge1$ and all configurations $\sigma,\tau$ we have
\[
 \langle\sigma|K_{N-w}(v)^m|\tau\rangle
 \ge(1-\varepsilon_N)^m\langle\sigma|K_{N-w}(h)^m|\tau\rangle .
\]
In the exponential series the factor $(1-\varepsilon_N)^m$ combines with $(t-2/N)^m$. Taking $\sigma=\tau=0^{N-w}$ and summing over $m$ gives
\[
 F_{N-w}(v,t-2/N)\ge U_{N-w}(t_N),
 \qquad t_N\coloneqq(1-\varepsilon_N)(t-2/N).
\]
Combining this estimate with the lower bound $b_N=(J_1/N)^w/w!$ for each outer factor and the upper bound $R_N(t)\le U_N(t)$ gives
\[
 b_N^2 U_{N-w}(t_N)\le R_N(t)\le U_N(t).
\]
To compare $U_{N-w}(t_N)$ with $U_{N-w}(t)$, apply~\eqref{eq:log-U-lipschitz} with $n=N-w$ and $s=t_N$. Since $t-t_N=2/N+\varepsilon_N(t-2/N)\ge0$, we obtain
\[
 \log U_{N-w}(t_N)\ge\log U_{N-w}(t)-(N-w)h_1(t-t_N).
\]
Taking logarithms in the two-sided bound for $R_N(t)$ and dividing by $N$ now gives
\[
 \frac{N-w}{N}\frac{\log U_{N-w}(t)}{N-w}
 -\frac{2\log(1/b_N)}{N}
 -\frac{N-w}{N}h_1(t-t_N)
 \;\le\;\frac{\log R_N(t)}{N}
 \;\le\;\frac{\log U_N(t)}{N}.
\]
The loss from filling and emptying sites $1,\ldots,w$ and the loss from replacing $t$ by $t_N$ obey, respectively,
\[
 \frac{2\log(1/b_N)}{N}=O\!\left(\frac{w\log N}{N}\right)\longrightarrow0,
 \qquad
 0\le\frac{N-w}{N}h_1(t-t_N)\le h_1(2/N+t\varepsilon_N)\longrightarrow0.
\]
Finally, $w/N\to0$, so $N-w\to\infty$. By the definition of $q(t)$ at this fixed $t$,
\[
 \lim_{N\to\infty}\frac{N-w}{N}\frac{\log U_{N-w}(t)}{N-w}=q(t).
\]
The two vanishing error terms therefore give $\liminf_{N\to\infty}N^{-1}\log R_N(t)\ge q(t)$. The upper bound $R_N(t)\le U_N(t)$ gives the matching $\limsup$.
At $t=0$ both weights equal one.
\end{proof}

The equality of the previous proposition allows us to infer analytic properties of the function $p_\gamma(t)$. 
\Needspace{7\baselineskip}
\begin{proposition}[Properties of the return rate]\label{prop:properties}
The function $p_\gamma$ is nondecreasing, convex and $h_1$-Lipschitz on $[0,\infty)$, where $h_1=\sum_{s\ge1}J_s=\sum_{s\ge1}\ee^{-s^\gamma}$.
Moreover, $p_\gamma(0)=0$ and $\lim_{t\to\infty}p_\gamma(t)=\infty$.
\end{proposition}

\begin{proof}
Fix $n\ge1$. In the working-spin basis $K_n(h)$ has
nonnegative entries, so the same holds for every power $K_n(h)^m$. In particular,
\[
 U_n(t)=\sum_{m=0}^\infty \frac{t^m}{m!}\,a_{n,m},\qquad
 a_{n,m}\coloneqq\langle 0^n|K_n(h)^m|0^n\rangle\ge0,\qquad a_{n,0}=1 .
\]
Thus $1=U_n(0)\le U_n(s)\le U_n(t)$ for $0\le s\le t$. For the normalized
logarithm $p_n(t)\coloneqq n^{-1}\log U_n(t)$, the proof of
Proposition~\ref{prop:limits} gives
\[
 p_n(0)=0,\qquad 0\le p_n(t)-p_n(s)\le h_1(t-s).
\]
Taking $n\to\infty$ at fixed $s,t$ gives $p_\gamma(0)=0$ and the same
two inequalities for $p_\gamma$. In particular, $p_\gamma$ is continuous.

To see why the logarithmic rate is convex, consider two parameters $0\le s<t$. At their midpoint we can split the exponential into factors with parameters $s/2$ and $t/2$. If we write $v_n(u)\coloneqq\ee^{(u/2)K_n(h)}|0^n\rangle$, self-adjointness of $K_n(h)$ gives
\[
 U_n\!\left(\frac{s+t}{2}\right)
 =\langle 0^n|\ee^{(s/2)K_n(h)}\ee^{(t/2)K_n(h)}|0^n\rangle
 =\langle v_n(s),v_n(t)\rangle .
\]
The squared norms of these two vectors are $U_n(s)$ and $U_n(t)$, respectively. Cauchy--Schwarz therefore bounds the return weight at the midpoint by the geometric mean $\sqrt{U_n(s)U_n(t)}$. Taking logarithms gives the average of the two logarithms on the right. After dividing by $n$ and passing to the limit, we obtain
\[
 p_\gamma\!\left(\frac{s+t}{2}\right)\le\frac{p_\gamma(s)+p_\gamma(t)}{2}.
\]
We can now apply the same inequality on each half of $[s,t]$. Repeated bisection gives
\[
 p_\gamma((1-\theta)s+\theta t)
 \le (1-\theta)p_\gamma(s)+\theta p_\gamma(t)
\]
for every $\theta=k/2^m$ with $0\le k\le 2^m$. These points are dense in $[0,1]$, so the continuity of $p_\gamma$ proved above gives the inequality for every $\theta\in[0,1]$.

It remains to prove that $p_\gamma(t)\to\infty$ as $t\to\infty$. For $t>0$, self-adjointness of $K_n(J)$ and completeness of the working-spin basis give
\[
 R_n(t)=\big\|\ee^{(t/2)K_n(J)}|0^n\rangle\big\|^2
 =\sum_{\sigma\in\{0,1\}^n}\big|\langle\sigma|\ee^{(t/2)K_n(J)}|0^n\rangle\big|^2
 \ge\big|\langle1^n|\ee^{(t/2)K_n(J)}|0^n\rangle\big|^2 .
\]
We bound the last matrix element from below by the term of order $n$ in its exponential series, since all terms are nonnegative. A sequence of $n$ single-spin flips from $0^n$ to $1^n$ flips each site exactly once, so it is specified by a permutation $\pi$ of the sites (Fig.~\ref{fig:order}). Just before $i$ flips, let $D_i(\pi)$ be its distance to the nearest
already occupied site to its left, including the fixed spin at site $0$. The flip amplitude
is at least $J_{D_i(\pi)}=\ee^{-D_i(\pi)^\gamma}$. Let $S_n$ be the set of all permutations of the $n$ sites. For any $g\colon S_n\to\mathbb R$, its uniform average over flip orders is
\[
 \mathbb E_\pi[g(\pi)]\coloneqq\frac{1}{n!}\sum_{\pi\in S_n}g(\pi).
\]
The simplex of flip times has volume $(t/2)^n/n!$ for each order. Summing their contributions therefore gives
\[
 \langle1^n|\ee^{(t/2)K_n(J)}|0^n\rangle
 \ge (t/2)^n\,\mathbb E_\pi\!
 \left[\exp\!\left(-\sum_{i=1}^n D_i(\pi)^\gamma\right)\right].
\]

\begin{figure}[htbp]
\centering
\begin{tikzpicture}[x=1.62cm,y=1cm,>=stealth,font=\small]
  \draw[proofgray!65] (0,0)--(5,0);
  \foreach \x in {0,1,3}
    \filldraw[draw=proofteal,fill=proofteal] (\x,0) circle[radius=3pt];
  \foreach \x in {2,4,5}
    \draw[draw=proofgray,fill=white,line width=.7pt] (\x,0) circle[radius=3pt];
  \foreach \x in {0,...,5}
    \node[below=3pt] at (\x,0) {$\x$};
  \node[above=3pt] at (0,0) {fixed in $|1\rangle$};
  \draw[->,proofteal,semithick] (3.03,.12) to[bend left=22]
    node[above=1pt] {$D_5=2$} (4.97,.12);
  \foreach \x/\conf/\tm in {0/0^n/0,2.5/1^n/{t/2},5/0^n/t}{
    \node at (\x,-1.05) {$|\conf\rangle$};
    \node[below=2pt,text=proofgray] at (\x,-1.22) {$\tm$};
  }
  \draw[->,proofblue] (.24,-1.05)--node[above] {fill} (2.24,-1.05);
  \draw[->,proofblue] (2.76,-1.05)--node[above] {empty} (4.76,-1.05);
\end{tikzpicture}
\caption{For the flip order $3,1,5,4,2$, the occupied sites just before site $5$
flips are $0,1,3$ (filled circles). Its nearest occupied site to the left is $3$,
so this flip has amplitude at least $J_2$. The lower row shows the working spins
at the beginning, midpoint and end of the return path.}
\label{fig:order}
\end{figure}
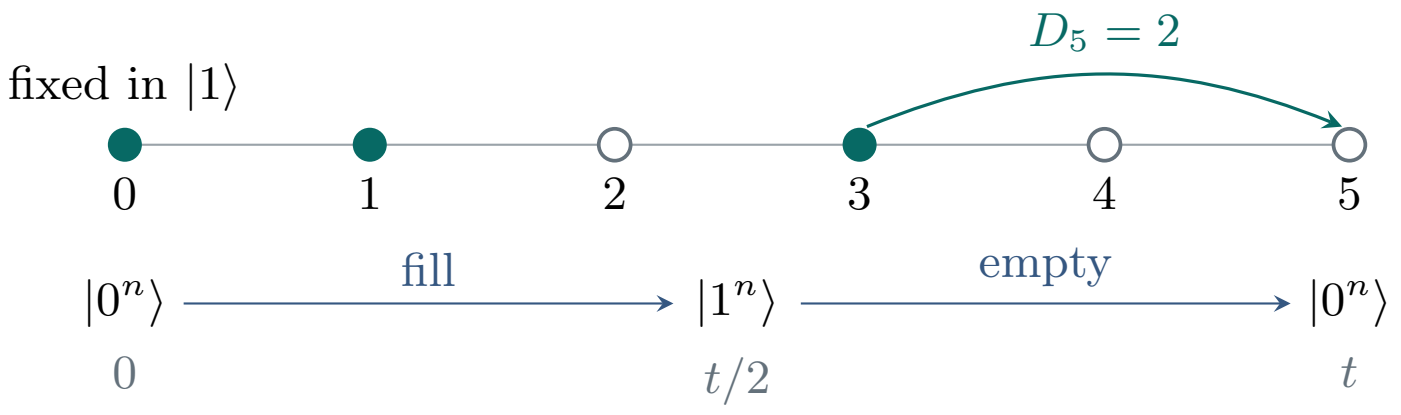

For $1\le k\le i$, the event $D_i\ge k$ means that $i$ flips first among
$i-k+1,\ldots,i$. Each of these $k$ sites is equally likely to be first, so
$\mathbb P_\pi(D_i\ge k)=1/k$. Since $D_i\le i$, summing the increments of $k^\gamma$ yields
\[
 \mathbb E_\pi[D_i(\pi)^\gamma]
 =\sum_{k=1}^i\frac{k^\gamma-(k-1)^\gamma}{k}.
\]
We are interested in the stretched-exponential case $0<\gamma<1$, since the argument fails as expected for the exponential decay $\gamma=1$. In this range the summand is $O(k^{\gamma-2})$, so the series converges even if we extend the sum to infinity. Its sum $c_\gamma\coloneqq\sum_{k\ge1}(k^\gamma-(k-1)^\gamma)/k$ therefore bounds the mean contribution of each flip to the exponent, however long the interval is. The sum of these $n$ contributions has mean at most $nc_\gamma$. Jensen's inequality then gives a preparation weight of at least $(t/2)^n\ee^{-nc_\gamma}$. Squaring and taking the logarithmic rate gives
\[
 p_\gamma(t)\ge 2\log(t/2)-2c_\gamma\xrightarrow[t\to\infty]{}\infty .\qedhere
\]
\end{proof}

\begin{remark}
At $\gamma=1$, the increment $k^\gamma-(k-1)^\gamma$ equals one, so the series defining $c_\gamma$ becomes the harmonic series $\sum_{k\ge1}1/k$, which diverges. The mean contribution at site $i$ is then $\sum_{k=1}^i1/k$ and grows with $i$. We therefore lose the bound per spin, independent of $n$, that we used to prove divergence of $p_\gamma(t)$ as $t\to\infty$.
\end{remark}

With all the ingredients in place our main result follows from a standard analysis argument.

\begin{proof} [Proof. Proposition \ref{prop:rate}]
By Proposition~\ref{prop:properties}, $p_\gamma$ is continuous, $p_\gamma(0)=0$ and
$p_\gamma(t)\to\infty$ as $t\to\infty$. The intermediate value theorem gives
$s>0$ with $p_\gamma(s)=4$. For any such $s$ and every $t>s$, convexity gives
\[
 4=p_\gamma(s)\le \Big(1-\frac{s}{t}\Big)p_\gamma(0)+\frac{s}{t}p_\gamma(t)
 =\frac{s}{t}p_\gamma(t).
\]
Thus $p_\gamma(t)\ge 4t/s>4$ for every $t>s$, so the crossing is unique.
\end{proof}

\subsection{Comparison of the blank and emitter sectors}\label{sec:comparison}

In this appendix we show a key lemma towards the main theorem, in which we bound the probability of finding blanks after conditioning on a measurement outcome in $A_r$. The idea of the proof is to bound this probability by counting the relative weight of paths that finish at a blank in $C_r$ with those that end at an emitter state $f$ in the same location.

Fix a finite interval $V\supseteq A_r\cup C_r$ and a site $x\in C_r$. Let $W_b$ and
$W_f$ be the unnormalized Gibbs weights of observing $P_r=1$ together with a
blank or an emitter at $x$, respectively,
\[
 W_\alpha\coloneqq\Tr(P_r\Pi_x^\alpha\ee^{-\beta H_V}),\qquad \alpha\in\{b,f\}.
\]
The trace $\Tr(P_r\ee^{-\beta H_V})$ sums over all four outcomes at $x$.
The contribution $W_f$ to that sum is strictly positive since it includes paths with no flips. Hence, we can bound
\[ \label{eq:WfWe}
 \omega_V(\Pi_x^b\mid P_r)
 =\frac{W_b}{\Tr(P_r\ee^{-\beta H_V})}\le\frac{W_b}{W_f}.
\]
If we replace an emitter at $x$ by a blank this cannot increase the weight of any path of spin flips
contributing to $W_f$. The following proof essentially quantifies that in order to bound the ratio $W_b/W_f$. To do this, we consider the first flip in each $I_j$, for which we can bound the relative decrease
from below independently of $j$ for all paths touching all intervals $I_j$. We then use the return rate bound from
Section~\ref{sec:rate} to show that paths leaving even just one of $I_2,\ldots,I_m$
empty throughout contribute to only a small fraction of $W_f$.

\Needspace{7\baselineskip}
\begin{proposition}[Conditional probability of a blank]\label{prop:comparison}
For $\beta>\beta_{\rm low}$ there is $c>0$ such that, for all sufficiently large $r$,
every finite interval $V\supseteq A_r\cup C_r$ and every $x\in C_r$,
\begin{equation}\label{eq:sectorbound}
 \omega_V(\Pi_x^b\mid P_r)
 \le \ee^{-(m-1)\eta_r}+m\ee^{-cd_2}=o(r^{-1}),
 \qquad \eta_r\coloneqq(1-\ee^{-1})\ee^{-2r}.
\end{equation}
\end{proposition}

\begin{proof}
We expand each diagonal matrix element in $W_b$ and $W_f$ using~\eqref{eq:paths}.
Since $x$ cannot flip in either sector, the same return paths $\pi$ on
$V\setminus\{x\}$ occur in both expansions. We can thus pair paths with the same
initial configuration off $x$ and the same ordered flip sites (between $0$'s and $1$'s) and times.
For a configuration $\sigma$ on $V\setminus\{x\}$, let
$\sigma^{(\alpha)}$ be its extension with value $\alpha$ at $x$. By~\eqref{eq:flip},
the two amplitudes
$a_\alpha(i,\sigma)\coloneqq a(i,\sigma^{(\alpha)})$ for a flip at $i$ satisfy 
\[
 a_f(i,\sigma)=a_b(i,\sigma)+\one_{\{i<x\}}\ee^{i-x}.
\]
This highlights that the effect of the exponential component of the Hamiltonian is to give additional weight to the paths of working spin flips that finish at an emitter, as opposed to those that finish at a blank. The reminder of the proof considers how much this difference impacts the ratio $W_b/W_f$.

Let $\pi$ is a path with $N$ flips and $\sigma_{k-1}$ is the configuration off $x$ just
before its $k$th flip. The two path weights satisfy
\[
 0\le w_b(\pi)\le w_f(\pi),\qquad
 w_\alpha(\pi)\coloneqq\prod_{k=1}^N a_\alpha(i_k,\sigma_{k-1}).
\]

Consider the \emph{first} flip in $I_j$ and let $i$ be its site. Since all
spins in $I_j$ are still empty by~\eqref{eq:tests}, only occupied sites to
the left of the entire interval can contribute to the first sum in~\eqref{eq:flip}.
For $j<m$, all sites between $I_{j+1}$ and $I_j$ are fixed blanks
(Fig.~\ref{fig:gap}). For $j=m$, the blanks extend to the left endpoint of
$A_r$. With $D_j\coloneqq 2^{d_j}-2d_j$, Eq.~\eqref{eq:intervals} gives
\begin{align*}
 \min I_j-\max I_{j+1}&=D_j+2 &&(j<m),\\
 \min I_m-(\min A_r-1)&=D_m+1 &&(j=m).
\end{align*}
Thus in the configuration $\sigma$ just before the flip, every occupied
site $y<i$ satisfies $i-y\ge D_j$. Since
$2^{d_j-1}\le D_j\le 2^{d_j}$, the tail estimate~\eqref{eq:tail} gives
\[
 \sum_{y<i:\,\sigma_y=1}J_{i-y}
 \le h_{D_j}\le C_\gamma D_j\ee^{-D_j^\gamma}
 \le C_\gamma 2^{d_j}\exp\!\big[-2^{\gamma(d_j-1)}\big]
 \le \ee^{-2d_j}.
\]
The last inequality holds for all sufficiently large $r$, uniformly in $j$,
since $2^{\gamma(d-1)}/d\to\infty$ and $d_j\ge d_1\to\infty$.

On the other hand, $A_r$ contains no emitters by definition, so every emitter to the right
of $i$ lies at some $y\ge-r+1$. Using $i\ge-r-2d_j$ to bound
$\ee^{-2d_j}\le\ee^{i+r}$, we obtain
\[
 a_f(i,\sigma)\le \ee^{-2d_j}+\sum_{y=-r+1}^{\infty}\ee^{i-y}
 \le \ee^{i+r}\left(1+\sum_{k=1}^{\infty}\ee^{-k}\right)
 =\frac{\ee^{i+r}}{1-\ee^{-1}} .
\]
Since $i<x$, the contribution of $x$ is $\ee^{i-x}$. It has the same factor
$\ee^i$ as the upper bound on $a_f(i,\sigma)$. Thus, for $0\le x<r$,
\[
 \frac{a_b(i,\sigma)}{a_f(i,\sigma)}
 =1-\frac{\ee^{i-x}}{a_f(i,\sigma)}
 \le 1-(1-\ee^{-1})\ee^{-r-x}\le 1-\eta_r .
\]

The proof now crucially divides the paths of $W_f$ and $W_b$ simultaneously into two sets, depending on whether they touch all intervals or if they miss at least one, and bounds the contributions of each separately.
First, suppose that $\pi$ contains at least one flip in each of $I_2,\ldots,I_m$.
Applying this estimate to the $m-1$ distinct first flips and $a_b\le a_f$
to all other flips gives
\[
 w_b(\pi)\le(1-\eta_r)^{m-1}w_f(\pi).
\]

As mentioned, consider separately the contribution $M_j$ to $W_f$ of paths with no
flip in $I_j$ for $2\le j\le m$. For these paths we use $w_b(\pi)\le w_f(\pi)$. A path with
no flips in several intervals contributes to each corresponding $M_j$, so
summing over all paths and integrating over the flip times in~\eqref{eq:paths} gives
\begin{equation}\label{eq:firstflip}
 W_b\le(1-\eta_r)^{m-1}W_f+\sum_{j=2}^m M_j .
\end{equation}

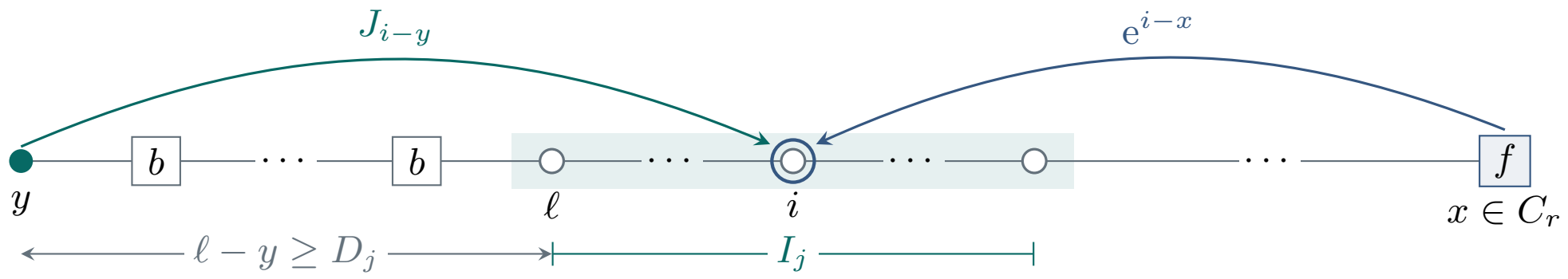
\begin{figure}[htbp]
\centering
\begin{tikzpicture}[x=1cm,y=1cm,font=\small,>=stealth]
  \fill[proofteal!10] (4.07,-.23) rectangle (8.73,.23);
  \draw[proofgray] (0,0)--(12.3,0);
  \fill[proofteal] (0,0) circle (2.8pt);
  \node[below=4pt] at (0,0) {$y$};
  \foreach \x in {1.12,3.28}
    \node[draw=proofgray,fill=white,minimum size=.40cm,inner sep=1pt] at (\x,0) {$b$};
  \foreach \x in {2.2,10.35}
    \node[fill=white,inner sep=1pt] at (\x,0) {$\cdots$};
  \foreach \x in {4.4,6.4,8.4}
    \draw[draw=proofgray,fill=white,semithick] (\x,0) circle (2.8pt);
  \foreach \x in {5.4,7.4}
    \node[fill=proofteal!10,inner sep=1pt] at (\x,0) {$\cdots$};
  \draw[proofblue,thick] (6.4,0) circle (5pt);
  \node[below=4pt] at (4.4,0) {$\ell$};
  \node[below=4pt] at (6.4,0) {$i$};
  \node[draw=proofblue,fill=proofblue!9,minimum size=.42cm,inner sep=1pt] at (12.3,0) {$f$};
  \node[below=5pt] at (12.3,0) {$x\in C_r$};
  \draw[->,proofteal,semithick] (0,.12) to[bend left=23]
    node[above] {$J_{i-y}$} (6.21,.14);
  \draw[->,proofblue,semithick] (12.3,.26) to[bend right=23]
    node[above] {$\ee^{i-x}$} (6.59,.14);
  \draw[<->,proofgray] (0,-.77)--node[fill=white,inner sep=2pt] {$\ell-y\ge D_j$} (4.4,-.77);
  \draw[|-|,proofteal] (4.4,-.77)--node[fill=white,inner sep=2pt] {$I_j$} (8.4,-.77);
\end{tikzpicture}
\caption{First flip in $I_j$ at site $i$ (ring). Here $j<m$ and the rightmost
site $y$ of $I_{j+1}$ is occupied. The blanks between $y$ and $\ell=\min I_j$
ensure that $i-y\ge D_j$. The arrows show the contributions of $y$ and the
emitter at $x$ to the flip amplitude.}
\label{fig:gap}
\end{figure}

It remains to upper-bound $M_j/W_f$. Fix $2\le j\le m$ and write
\[
 S\coloneqq V\setminus I_j,\qquad \ell\coloneqq\min I_j=-r-2d_j,\qquad
 n\coloneqq d_j-2.
\]
Thus $I_j$ consists of site $\ell$ and the $n$ sites to its right. Let $P_S$ be
the product of the factors of $P_r$ supported on $S$. In the tensor product
order $S,I_j$ we have $P_r=P_S\otimes|0^{n+1}\rangle\langle0^{n+1}|$.
On every path counted by $M_j$ the spins in $I_j$ remain empty, so they
contribute zero to both sums in~\eqref{eq:flip} for every flip in $S$.
Conversely, keeping $I_j$ empty uniquely extends each return path on $S$
starting in a configuration selected by $P_S\Pi_x^f$. Hence
\[
 M_j=\Tr_S\!\left(P_S\Pi_x^f\ee^{-\beta H_S}\right).
\]

To bound $W_f$ from below, we now allow the emitter at $x$ to flip the spin
at $\ell$. While $\ell$ is occupied, it plays the role of the fixed spin at
site $0$ in Section~\ref{sec:rate}. We first show how to separate the resulting
return weight on $I_j$ from the weight $M_j$ on $S$.

In the trace defining $W_f$, we may restrict to the invariant subspace where
$x$ is an emitter and $I_j$ consists of working spins. There $\Pi_x^f=\one$,
$X_x=0$ and $\Pi_k^f=0$ for every $k\in I_j$. By~\eqref{eq:interaction},
the contribution of $(\ell,x)$ and all pairs within $I_j$ to $-H_V$ is
\[
 L_j\coloneqq \ee^{\ell-x}X_\ell+
 \sum_{\ell\le y<z\le\ell+n}J_{z-y}\Pi_y^1 X_z .
\]
Every other pair joining $S$ to $I_j$ has nonnegative flip amplitudes.
For any two basis configurations $\sigma,\tau$ in the above subspace we therefore have
\[
 \langle\sigma|(-H_V)|\tau\rangle
 \ge\langle\sigma|\big((-H_S)\otimes\one_{I_j}+\one_S\otimes L_j\big)|\tau\rangle .
\]
As in the proof of Proposition~\ref{prop:limits}, the entrywise inequality
passes to the exponentials. The two summands on the right commute, and
$P_r\Pi_x^f$ selects diagonal entries in this basis. It follows that
\begin{align*}
 W_f
 &\ge \Tr_S\!\left(P_S\Pi_x^f\ee^{-\beta H_S}\right)
       \langle0^{n+1}|\ee^{\beta L_j}|0^{n+1}\rangle\\
 &=M_j\,\langle0^{n+1}|\ee^{\beta L_j}|0^{n+1}\rangle .
\end{align*}

It remains to lower bound the term $\langle0^{n+1}|\ee^{\beta L_j}|0^{n+1}\rangle $. Let us split the interval $[0,\beta]$ into three intervals of lengths $u,t,u$, where
\[
 u\coloneqq\frac{\beta-\beta_{\rm low}}4>0,\qquad
 t\coloneqq\beta-2u=\frac{\beta+\beta_{\rm low}}2>\beta_{\rm low}.
\]
Write $\xi_0\coloneqq 0^{n+1}$ and $\xi_1\coloneqq 10^n$. We insert the
working-spin basis at times $u$ and $\beta-u$ and retain only $\xi_1$ at
both times. By symmetry of $L_j$ and nonnegativity of the matrix elements,
\begin{align*}
 \langle\xi_0|\ee^{\beta L_j}|\xi_0\rangle
 &=\langle\xi_0|\ee^{uL_j}\ee^{tL_j}\ee^{uL_j}|\xi_0\rangle\\
 &\ge \big|\langle\xi_1|\ee^{uL_j}|\xi_0\rangle\big|^2
       \langle\xi_1|\ee^{tL_j}|\xi_1\rangle .
\end{align*}
In each outer interval we keep one flip at $\ell$ (Fig.~\ref{fig:time}).
The linear term in the exponential gives
\[
 \langle\xi_1|\ee^{uL_j}|\xi_0\rangle
 \ge u\langle\xi_1|L_j|\xi_0\rangle
 =u\ee^{\ell-x}=u\ee^{-(r+2d_j+x)}.
\]
In the middle interval we keep $\ell$ occupied throughout. Its contribution
to the flip amplitude at $\ell+k$ is then $J_k$ for $1\le k\le n$. Thus
by~\eqref{eq:root},
\[
 \langle 1\sigma|L_j|1\tau\rangle
 =\langle\sigma|K_n(J)|\tau\rangle,\qquad \sigma,\tau\in\{0,1\}^n.
\]
Restricting every intermediate configuration in each power of $L_j$ to
have first spin $1$ therefore gives
\[
 \langle\xi_1|\ee^{tL_j}|\xi_1\rangle
 \ge\sum_{k\ge0}\frac{t^k}{k!}\langle0^n|K_n(J)^k|0^n\rangle
 =R_n(t).
\]
Combining the three factors and substituting $n=d_j-2$ yields
\begin{equation}\label{eq:insertion}
 W_f\ge M_j\,u^2\ee^{-2r-4d_j-2x}R_{d_j-2}(t).
\end{equation}

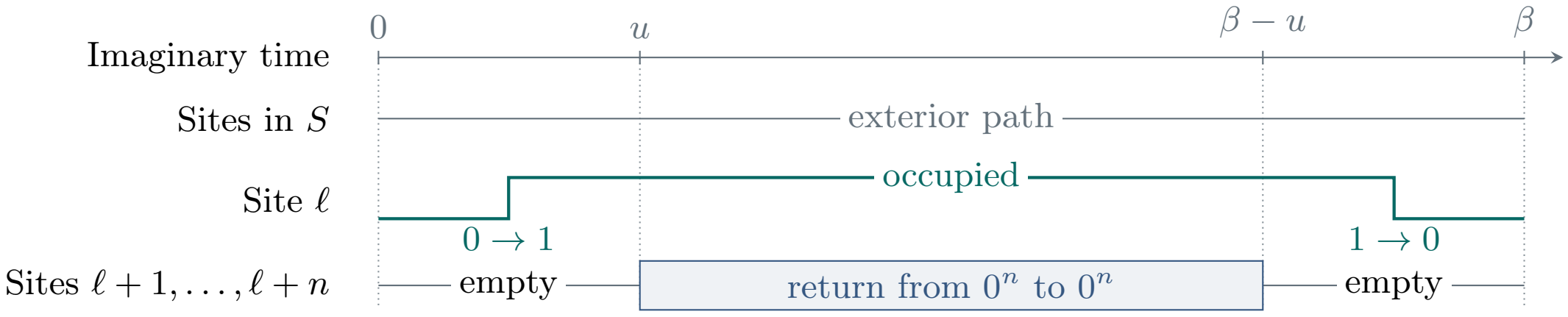
\begin{figure}[htbp]
\centering
\begin{tikzpicture}[x=1cm,y=1cm,font=\small,>=stealth]
  \foreach \x/\lab in {0/0,2.35/u,7.95/{\beta-u},10.3/\beta}{
    \draw[proofgray!75,densely dotted] (\x,0)--(\x,-2.24);
    \draw[proofgray] (\x,-.06)--(\x,.06) node[above] {$\lab$};
  }
  \draw[->,proofgray] (0,0)--(10.65,0);
  \node[anchor=east] at (-.32,0) {Imaginary time};
  \node[anchor=east] at (-.32,-.55) {Sites in $S$};
  \draw[proofgray] (0,-.55)--node[fill=white,inner sep=2pt] {exterior path} (10.3,-.55);
  \node[anchor=east] at (-.32,-1.28) {Site $\ell$};
  \draw[thick,proofteal] (0,-1.45)--(1.17,-1.45)--(1.17,-1.08)
    --node[fill=white,inner sep=2pt] {occupied} (9.13,-1.08)--(9.13,-1.45)--(10.3,-1.45);
  \foreach \x/\lab in {1.17/{0\to1},9.13/{1\to0}}
    \node[below,inner sep=2pt,text=proofteal] at (\x,-1.45) {$\lab$};
  \node[anchor=east] at (-.32,-2.05) {Sites $\ell+1,\ldots,\ell+n$};
  \draw[proofgray] (0,-2.05)--(10.3,-2.05);
  \foreach \x in {1.17,9.13}
    \node[fill=white,inner sep=2pt] at (\x,-2.05) {empty};
  \draw[draw=proofblue,fill=proofblue!8] (2.35,-2.27) rectangle (7.95,-1.83);
  \node[text=proofblue] at (5.15,-2.05) {return from $0^n$ to $0^n$};
\end{tikzpicture}
\caption{Paths retained in the lower bound on $W_f$. Each of the two flips at
$\ell$ contributes $u\ee^{\ell-x}$ after integration over its time. Between
$u$ and $\beta-u$, the occupied spin at $\ell$ supplies the field $J_k$ at
$\ell+k$, so the other $n=d_j-2$ spins have return weight $R_n(\beta-2u)$.}
\label{fig:time}
\end{figure}

The two flips at $\ell$ account for the term $-4d_j$ in the exponent
in~\eqref{eq:insertion}. 
The return weight considered in Appendix \ref{sec:rate} compensates for this
decaying term. To see that, recall that $t>\beta_{\rm low}$, so $p_\gamma(t)>4$ by
Proposition~\ref{prop:rate}. Choose $c>0$ such that $4+2c<p_\gamma(t)$.
By~\eqref{eq:rate} there is $n_0$ such that
\[
 \log R_n(t)\ge(4+2c)n\qquad(n\ge n_0).
\]
For every $j\ge2$ we have $d_j\ge d_2=2^{d_1}\ge 2^{8(r+1)}$.
In particular, $d_j-2\ge n_0$ for all sufficiently large $r$. Using $x<r$ gives
\begin{align*}
 \log\!\left(u^2\ee^{-2r-4d_j-2x}R_{d_j-2}(t)\right)
 &\ge 2\log u-4r-4d_j+(4+2c)(d_j-2)\\
 &=2c d_j-4r-2(4+2c)+2\log u\\
 &\ge c d_j .
\end{align*}
The last step holds uniformly in $j$ because $r/d_2\to0$. This is why
we started with $I_2$ in~\eqref{eq:firstflip}. For $I_1$, $d_1$ is only
of order $r$ and $c$ may be arbitrarily small.
It follows from~\eqref{eq:insertion} that
\[
 \frac{M_j}{W_f}\le\ee^{-cd_j}\le\ee^{-cd_2}\qquad(2\le j\le m).
\]
This allows us to return to the bounds in~\eqref{eq:firstflip}. Dividing that equation by $W_f$ and using $1-\eta_r\le\ee^{-\eta_r}$ now gives
\[
 \omega_V(\Pi_x^b\mid P_r)\le\frac{W_b}{W_f}
 \le (1-\eta_r)^{m-1}+\sum_{j=2}^m\frac{M_j}{W_f}
 \le\ee^{-(m-1)\eta_r}+m\ee^{-cd_2}.
\]
Finally, $m=\lceil\ee^{3r}\rceil$ and $d_2\ge2^{8(r+1)}$ imply
\[
 (m-1)\eta_r\ge (1-\ee^{-1})(\ee^r-\ee^{-2r}),\qquad
 r m\ee^{-cd_2}\le r(\ee^{3r}+1)\exp[-c\,2^{8(r+1)}]\longrightarrow0 .
\]
Both terms in \eqref{eq:sectorbound} are therefore $o(r^{-1})$.
\end{proof}


\FloatBarrier
\subsection{Proof of Theorem~\ref{thm:main}}\label{sec:low-temperature-conclusion}

We now put everything together to prove
Theorem~\ref{thm:main}, which describes how observing the pattern $P_r=1$ on $A_r$
changes the probability of finding no blank in $C_r$. 

\begin{proof}
The equilibrium bound follows from Lemma~\ref{lem:equilibrium} by taking
$V\uparrow\mathbb Z$ at fixed $r$. To prove the conditional bound, fix
$\beta>\beta_{\rm low}$. By~\eqref{eq:tests}, $Q_r=0$ precisely when at least
one site of $C_r$ is blank. The union bound and Proposition~\ref{prop:comparison} therefore give
\[
 1-\omega_V(Q_r\mid P_r)
 \le\sum_{x\in C_r}\omega_V(\Pi_x^b\mid P_r)
 \le r\big(\ee^{-(m-1)\eta_r}+m\ee^{-cd_2}\big).
\]
Since $(m-1)\eta_r\ge(1-\ee^{-1})(\ee^r-\ee^{-2r})$, $m\le\ee^{3r}+1$ and
$d_2\ge2^{8(r+1)}$, the right-hand side is at most $\exp[-b_{\beta,\gamma}\ee^r]$
for some $b_{\beta,\gamma}>0$ and all sufficiently large $r$, uniformly in $V$.
As $\omega(P_r)>0$, taking $V\uparrow\mathbb Z$ at fixed $r$ proves~\eqref{eq:conclusion}.
For all sufficiently large $r$, $\omega(Q_r\mid P_r)>\omega(Q_r)$, and Lemma~\ref{lem:equilibrium} gives
\[
 \delta_{\beta,\gamma}^{\,r}
 \le 1-|\omega(Q_r\mid P_r)-\omega(Q_r)|
 = \omega(Q_r)+1-\omega(Q_r\mid P_r)
 \le 2(1-\delta_{\beta,\gamma})^r .
\]
For fixed $s\ge1$, each $r\ge s$ is admissible in~\eqref{def:ltqo-decay} since $d(A_r,C_r)=r$. Using the normalization for measurement effects from Section~\ref{sec:interior-ltqo} gives
\[
 1\ge\tfrac12\lambda_\beta(s)\ge|\omega(Q_r\mid P_r)-\omega(Q_r)|\longrightarrow1 .
\]

For the mixing condition, put $A=A_r$, $C=C_r$ and let $\mu_r$ be the largest
eigenvalue of $(\rho_A\otimes\rho_C)^{-1/2}\rho_{AC}(\rho_A\otimes\rho_C)^{-1/2}$.
The inverses exist by \eqref{eq:faithful}. Conjugating this matrix's upper bound
$\mu_r\one$ by $(\rho_A\otimes\rho_C)^{1/2}$ gives
$\rho_{AC}\le\mu_r(\rho_A\otimes\rho_C)$. Taking the trace against $P_rQ_r$ gives
$\omega(P_rQ_r)\le\mu_r\omega(P_r)\omega(Q_r)$.
By similarity, $\mu_r$ is also an eigenvalue of $\rho_{AC}(\rho_A\otimes\rho_C)^{-1}$.
Since $\omega(Q_r\mid P_r)\to1$, for all sufficiently large $r\ge s$ we obtain from~\eqref{eq:mixing-cond}
\[
 \MC_\beta(s)\ge\big\|\rho_{AC}(\rho_A\otimes\rho_C)^{-1}-\one\big\|
 \ge\mu_r-1\ge\frac{\omega(Q_r\mid P_r)}{\omega(Q_r)}-1
 \ge \tfrac12(1-\delta_{\beta,\gamma})^{-r}-1
 \xrightarrow[r\to\infty]{}\infty.\qedhere
\]
\end{proof}

\subsection{Dependence on the measured pattern}\label{sec:pattern-thresholds}

We have shown that LTQO fails for $0<T<T_{\rm low}$ and holds for $T>T_{\rm high}$.
Could we sharpen the high-temperature estimate so that $T_{\rm high}=T_{\rm low}$?
The bound above $T_{\rm high}$ holds for all pairs of observables, whereas the proof below
$T_{\rm low}$ uses only $P_r$ and $Q_r$.

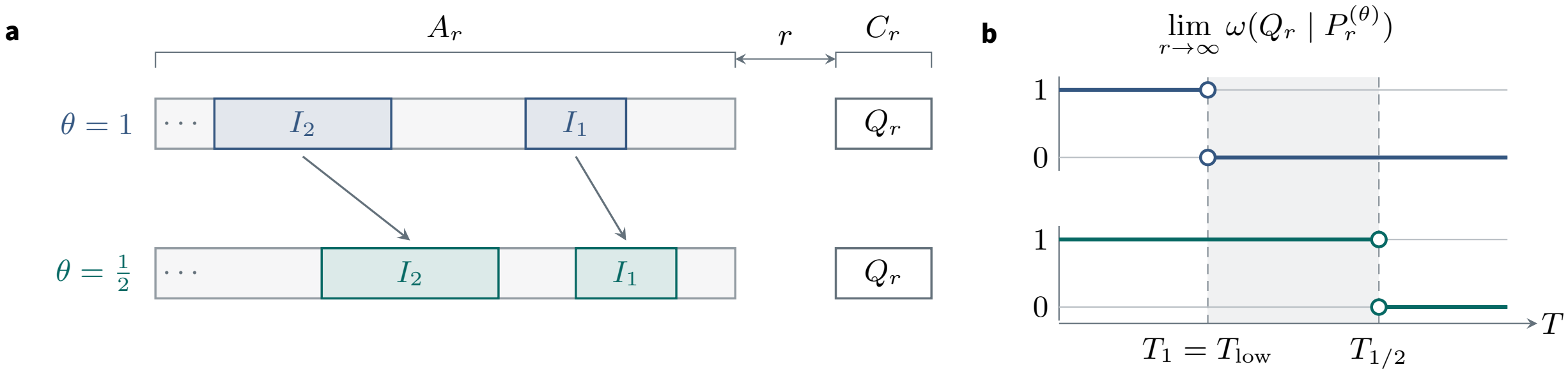
\begin{figure}[!htb]
\centering
\begin{tikzpicture}[x=1cm,y=1cm,font=\small,>=stealth,
  block/.style={line width=.65pt,inner sep=1pt},
  panel/.style={font=\sffamily\bfseries\small,inner sep=0pt}]
  \node[panel] at (.14,.94) {a};
  \node[panel] at (10.25,.94) {b};
  \draw[proofgray] (1.62,.58)--(1.62,.74)--(7.62,.74)--(7.62,.58);
  \node at (4.62,.99) {$A_r$};
  \draw[proofgray] (8.66,.58)--(8.66,.74)--(9.65,.74)--(9.65,.58);
  \node at (9.155,.99) {$C_r$};
  \draw[<->,proofgray] (7.62,.67)--node[above=1pt,text=black] {$r$} (8.66,.67);
  \node at (13.22,.96) {$\displaystyle\lim_{r\to\infty}\omega(Q_r\mid P_r^{(\theta)})$};

  \foreach \y/\col/\th/\leftpos/\rightpos in
      {0/proofblue/1/2.23/5.45,-1.55/proofteal/{\frac12}/3.34/5.97}{
    \begin{scope}[shift={(0,\y)}]
      \node[anchor=east,text=\col] at (1.51,0) {$\theta=\th$};
      \draw[block,draw=proofgray!70,fill=proofgray!6] (1.62,-.26) rectangle (7.62,.26);
      \node[text=proofgray] at (1.91,0) {$\cdots$};
      \draw[block,draw=\col,fill=\col!14] (\leftpos,-.26) rectangle ++(1.83,.52);
      \draw[block,draw=\col,fill=\col!14] (\rightpos,-.26) rectangle ++(1.04,.52);
      \node[text=\col] at ({\leftpos+.915},0) {$I_2$};
      \node[text=\col] at ({\rightpos+.52},0) {$I_1$};
      \draw[block,draw=proofgray,fill=white] (8.66,-.26) rectangle (9.65,.26);
      \node at (9.155,0) {$Q_r$};
    \end{scope}
  }
  \foreach \a/\b in {3.145/4.255,5.97/6.49}
    \draw[->,proofgray,semithick] (\a,-.34)--(\b,-1.21);

  \fill[proofgray!10] (12.51,.48) rectangle (14.28,-2.07);
  \foreach \x/\lab in {12.51/{T_1=T_{\rm low}},14.28/{T_{1/2}}}{
    \draw[densely dashed,proofgray!80] (\x,.48)--(\x,-2.07);
    \node[below=1pt] at (\x,-2.07) {$\lab$};
  }
  \foreach \y/\col/\threshold in {0/proofblue/12.51,-1.55/proofteal/14.28}{
    \begin{scope}[shift={(0,\y)}]
      \draw[proofgray] (10.97,-.49)--(10.97,.49);
      \foreach \h/\v in {.35/1,-.35/0}{
        \node[anchor=east,inner sep=2pt] at (10.94,\h) {$\v$};
        \draw[proofgray!45,thin] (10.97,\h)--(15.61,\h);
      }
      \draw[\col,line width=1.15pt] (10.97,.35)--(\threshold,.35)
        (\threshold,-.35)--(15.61,-.35);
      \foreach \h in {-.35,.35}
        \draw[\col,fill=white,line width=.85pt] (\threshold,\h) circle (2.15pt);
    \end{scope}
  }
  \draw[->,proofgray] (10.97,-2.07)--(15.92,-2.07) node[right,inner sep=1pt,text=black] {$T$};
\end{tikzpicture}
\caption{\textbf{a,} Reducing $\theta$ from $1$ to $1/2$ shifts each block $I_j$ of empty spins by $d_j/2$ sites
towards $C_r$ (two rightmost blocks shown, not to scale). \textbf{b,} For $T_1<T<T_{1/2}$ (shaded),
the limiting probability of $Q_r=1$ is zero for the original pattern and one for the shifted pattern.
Open circles mark the undetermined limits.}
\label{fig:pattern-shift}
\end{figure}

We now show that $T_{\rm low}$ is sharp for this pair. By moving the blocks of empty spins
closer to $C_r$, we can still detect the failure of LTQO at temperatures above
$T_{\rm low}$. We keep the Hamiltonian, the intervals $A_r,C_r$ and the observable $Q_r$ fixed.
For $\theta>0$ put
\[
 a_j\coloneqq\lceil\theta d_j\rceil,\qquad
 I_j^{(\theta)}\coloneqq[-r-a_j-d_j,-r-a_j-2],\qquad
 W_r^{(\theta)}\coloneqq\bigcup_{j=1}^m I_j^{(\theta)} .
\]
For all sufficiently large $r$ the $I_j^{(\theta)}$ are disjoint intervals in $A_r$, each of length $d_j-1$.
Write $P_r^{(\theta)}$ for the projector in~\eqref{eq:tests} with $W_r$ replaced by $W_r^{(\theta)}$.
In particular, $P_r^{(1)}=P_r$. See Fig.~\ref{fig:pattern-shift} for $\theta=1$ and $1/2$.

\begin{proposition}[Transition for a fixed pattern]\label{prop:pattern-thresholds}
\leavevmode\newline
For every $\theta>0$ there is a unique $T_\theta>0$ with $p_\gamma(1/T_\theta)=2(1+\theta)$, and
\[
 \lim_{r\to\infty}\omega(Q_r\mid P_r^{(\theta)})=
 \begin{cases}
  1,&0<T<T_\theta,\\
  0,&T>T_\theta .
 \end{cases}
\]
The temperature $T_\theta$ is strictly decreasing in $\theta$. In particular, $T_1=T_{\rm low}$.
\end{proposition}

\begin{proof}
By Proposition~\ref{prop:properties},
\[
 p_\gamma(0)=0,\qquad \lim_{t\to\infty}p_\gamma(t)=\infty,\qquad
 p_\gamma(t)\ge\frac{t}{s}p_\gamma(s)\quad(0<s<t).
\]
Continuity and the last inequality give a unique $\beta_\theta>0$ with $p_\gamma(\beta_\theta)=2(1+\theta)$, and
\[
 \theta<\theta'\ \Longrightarrow\ \beta_\theta<\beta_{\theta'}
 \ \Longrightarrow\ T_\theta>T_{\theta'},\qquad
 T_\theta=\beta_\theta^{-1},\qquad T_1=T_{\rm low}.
\]

We now fix $\theta>0$ and, for readability, omit the superscript $(\theta)$ for the remainder of the proof.
In both regimes we need to bound the contribution of sites outside $I_j$ to flips inside $I_j$. Let $V\supseteq A_r\cup C_r$ be a finite interval and set
\[
 \ell_j=\min I_j=-r-a_j-d_j,\quad z_j=\max I_j=-r-a_j-2,\quad
 D_j=\left\lfloor\tfrac12\min\{1,\theta\}2^{d_j}\right\rfloor .
\]
For $i\in I_j$ and any occupied $y<\ell_j$, the intervening blanks give, for large $r$,
\[
 i-y\ge
 \begin{cases}
  \ell_j-z_{j+1}=a_{j+1}+2-a_j-d_j,& j<m,\\
  \ell_m-\min A_r+1=d_{m+1}+1-a_m-d_m,& j=m
 \end{cases}
 \ \ge D_j .
\]
By~\eqref{eq:tail}, $h_{D_j}\le C_\gamma D_j\ee^{-D_j^\gamma}\le\ee^{-a_j-d_j}\le\ee^{i+r}$.
The exterior contribution to~\eqref{eq:flip} therefore satisfies
\begin{equation}\label{eq:pattern-field}
 \sum_{\substack{y<\ell_j\\\sigma_y=1}}J_{i-y}
 +\sum_{\substack{y>i\\\sigma_y=f}}\ee^{i-y}
 \le h_{D_j}+\sum_{y\ge-r+1}\ee^{i-y}
 \le \frac{\ee^{i+r}}{1-\ee^{-1}}\eqqcolon b_i .
\end{equation}

\underline{Below $T_\theta$.}
As in Section~\ref{sec:comparison}, fix $x\in C_r$ and compare a blank with an emitter at $x$.
Before the first flip in $I_j$, all its spins are empty, so~\eqref{eq:pattern-field} bounds the full flip amplitude. Thus
\[
 a_f(i,\sigma)\le b_i,\qquad
 \frac{a_b(i,\sigma)}{a_f(i,\sigma)}
 =1-\frac{\ee^{i-x}}{a_f(i,\sigma)}
 \le 1-(1-\ee^{-1})\ee^{-r-x}\le 1-\eta_r .
\]
We next bound the weight $M_j$ of paths that skip $I_j$.
Moving $I_j$ changes the cost of flipping $\ell_j$ twice but leaves the return weight
of the $d_j-2$ spins to its right unchanged. Choose $u>0$ with $t=\beta-2u>0$ and $p_\gamma(t)>2(1+\theta)$.
Inserting two flips at $\ell_j$ as in~\eqref{eq:insertion} gives
\[
 \frac{W_f}{M_j}\ge u^2\ee^{2(\ell_j-x)}R_{d_j-2}(t).
\]
By~\eqref{eq:rate}, uniformly in $j\ge2$ and $x\in C_r$,
\begin{align*}
 \frac1{d_j}\log\frac{W_f}{M_j}
 &\ge\frac{2\log u-2(r+x)}{d_j}
      -2\left(1+\frac{a_j}{d_j}\right)
      +\frac{d_j-2}{d_j}\frac{\log R_{d_j-2}(t)}{d_j-2}\\
 &\ge p_\gamma(t)-2(1+\theta)-o(1)\ge c>0,
\end{align*}
since $r/d_2\to0$ and $0\le a_j-\theta d_j<1$. Hence paths that skip $I_j$ contribute
at most a fraction $\ee^{-cd_j}$ of $W_f$. Combining this with~\eqref{eq:firstflip} gives
\begin{align*}
 1-\omega_V(Q_r\mid P_r)
 &\le r\max_{x\in C_r}\omega_V(\Pi_x^b\mid P_r)
 \le r\max_{x\in C_r}\frac{W_b}{W_f}\\
 &\le r\left[(1-\eta_r)^{m-1}+\max_{x\in C_r}\sum_{j=2}^m\frac{M_j}{W_f}\right]\\
 &\le r\left[\ee^{-(m-1)\eta_r}+m\ee^{-cd_2}\right]\xrightarrow[r\to\infty]{}0 .
\end{align*}

\underline{Above $T_\theta$.}
Let $S=V\setminus A_r$. For the denominator we keep only paths with no flips in $A_r$.
All spins there remain empty or blank, so they contribute nothing to flips in $S$. Hence
\[
 \Tr(P_r\ee^{-\beta H_V})\ge\Tr_S\ee^{-\beta H_S}=Z_S .
\]
For the numerator, we bound the flip amplitudes on $S$ and on each $I_j$ separately.
For flips in $S$, treating every spin in $W_r$ as occupied gives the field
\[
 F\coloneqq\sum_{\substack{y\in S\\y>-r}}\left(\sum_{i\in W_r}J_{y-i}\right)X_y,
 \qquad \|F\|\le\sum_{s\ge a_1}sJ_s=o(1).
\]
For flips in $I_j$, we retain the interactions within $I_j$ and bound the exterior field at $i$
by $b_i$ from~\eqref{eq:pattern-field}. The resulting flip operator and its return weight are
\[
 L_j\coloneqq\sum_{i\in I_j}\left(b_i\one+\sum_{\substack{y\in I_j\\y<i}}J_{i-y}\Pi_y^1\right)X_i,
 \qquad B_j\coloneqq\langle0^{d_j-1}|\ee^{\beta L_j}|0^{d_j-1}\rangle .
\]
On the invariant sector with working spins on $W_r$ and blanks on $A_r\setminus W_r$,
\eqref{eq:pattern-field} and $\Pi_i^1\le_{\rm ent}\one$ now give the entrywise bound
\[
 0\le_{\rm ent}-H_V\le_{\rm ent} (-H_S+F)+\sum_{j=1}^m L_j .
\]
Since $-H_S+F,L_1,\ldots,L_m$ act on disjoint sets, we have
\begin{align*}
 \ee^{-\beta H_V}
 &\le_{\rm ent}\ee^{\beta(-H_S+F)}\otimes\bigotimes_{j=1}^m\ee^{\beta L_j}\\
 \shortintertext{and}
 \Tr(P_r Q_r\ee^{-\beta H_V})
 &\le\Tr_S(Q_r\ee^{\beta(-H_S+F)})\prod_{j=1}^m B_j .
\end{align*}
Since $[Q_r,H_S]=[Q_r,F]=0$, min--max on $\operatorname{ran}Q_r$ bounds the change in the trace
due to $F$. We then apply~\eqref{eq:single} on $S$ as in Lemma~\ref{lem:equilibrium} to obtain
\begin{equation}\label{eq:pattern-product}
 \begin{aligned}
 \omega_V(Q_r\mid P_r)
 &\le\ee^{\beta\|F\|}\frac{\Tr_S(Q_r\ee^{-\beta H_S})}{Z_S}\prod_{j=1}^m B_j\le\ee^{\beta\|F\|}(1-\delta_{\beta,\gamma})^r\prod_{j=1}^m B_j .
 \end{aligned}
\end{equation}

Each $B_j$ includes a contribution of one from the path with no flips. To show that
$\prod_j B_j\to1$, we bound $\sum_j(B_j-1)$.
Since $p_\gamma(\beta)<2(1+\theta)$, continuity and~\eqref{eq:rate} give $\varepsilon>0$, $\lambda$ and $C$ such that
\[
 \max\{2,p_\gamma((1+\varepsilon)\beta)\}<\lambda<2(1+\theta),\qquad
 U_k((1+\varepsilon)\beta)\le C\ee^{\lambda k}\quad(k\ge0)
\]
with $U_0=1$. Let $B_{j,k}$ be the weight of returns whose
\emph{leftmost site ever flipped} is $i=z_j-k$ (Fig.~\ref{fig:leftmost-return}). Then
\[
 B_j=1+\sum_{k=0}^{d_j-2}B_{j,k},\qquad
 \#\{\text{flips at }i\}=2\ell,\quad \ell\ge1 .
\]

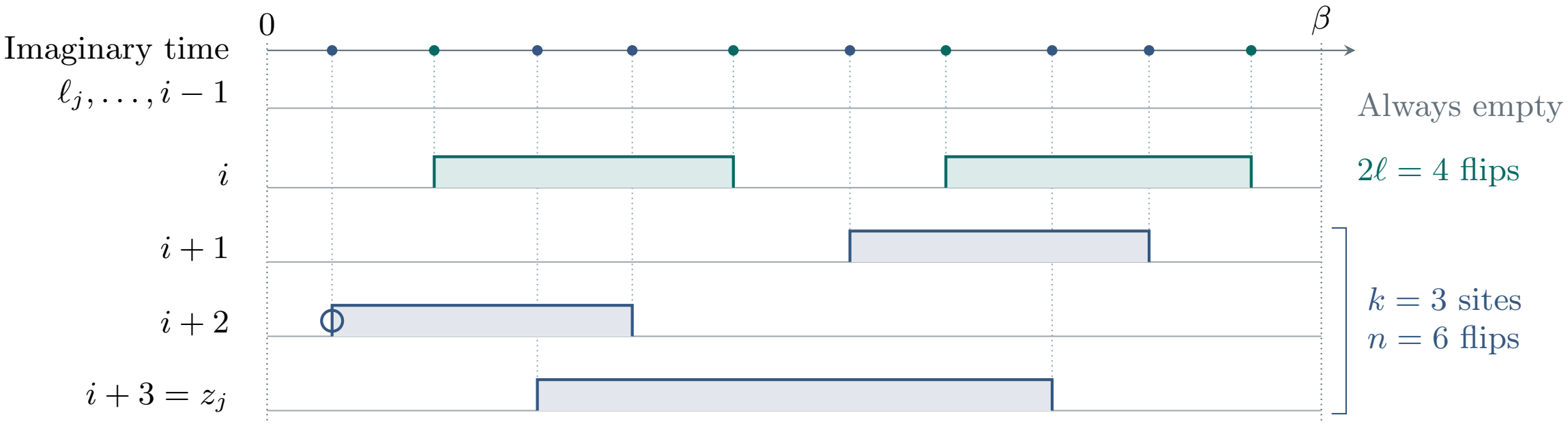
\begin{figure}[!htb]
\centering
\begin{tikzpicture}[x=1cm,y=1cm,font=\small,>=stealth]
  \node[anchor=east] at (-.25,0) {Imaginary time};
  \draw[->,proofgray] (0,0)--(10.55,0);
  \foreach \x/\lab in {0/0,10.22/\beta}{
    \draw[proofgray,densely dotted] (\x,.07)--(\x,-3.6);
    \node[above=1pt] at (\x,0) {$\lab$};
  }
  \foreach \y/\lab in {-.56/{\ell_j,\ldots,i-1},-1.33/i,-2.05/{i+1},-2.77/{i+2},-3.49/{i+3=z_j}}{
    \node[anchor=east] at (-.25,{\y+.13}) {$\lab$};
    \draw[proofgray!60] (0,\y)--(10.22,\y);
  }
  \node[anchor=west,text=proofgray] at (10.45,-.56) {Always empty};
  \foreach \x/\y/\col in {.63/-2.77/proofblue,1.62/-1.33/proofteal,
      2.62/-3.49/proofblue,3.54/-2.77/proofblue,4.52/-1.33/proofteal,
      5.65/-2.05/proofblue,6.58/-1.33/proofteal,7.61/-3.49/proofblue,
      8.55/-2.05/proofblue,9.54/-1.33/proofteal}{
    \draw[\col!52,densely dotted] (\x,0)--(\x,{\y+.3});
    \fill[\col] (\x,0) circle (1.45pt);
  }
  \foreach \y/\a/\b/\col in {-1.33/1.62/4.52/proofteal,-1.33/6.58/9.54/proofteal,
       -2.05/5.65/8.55/proofblue,-2.77/.63/3.54/proofblue,-3.49/2.62/7.61/proofblue}{
    \fill[\col!14] (\a,\y) rectangle (\b,{\y+.3});
    \draw[\col,thick] (\a,\y)--(\a,{\y+.3})--(\b,{\y+.3})--(\b,\y);
  }
  \node[anchor=west,text=proofteal] at (10.45,-1.18) {$2\ell=4$ flips};
  \draw[proofblue] (10.32,-1.72)--(10.46,-1.72)--(10.46,-3.52)--(10.32,-3.52);
  \node[anchor=west,text=proofblue,align=left] at (10.55,-2.62) {$k=3$ sites\\$n=6$ flips};
  \draw[proofblue,thick] (.63,-2.62) circle (2.9pt);
\end{tikzpicture}
\caption{A return contributing to $B_{j,3}$. Raised segments mark occupied spins.
The first flip (ring) is at $i+2$, while $i$ is the leftmost site that flips.
There are $\binom{10}{4}$ ways to interleave its four flips with a fixed sequence of six flips to its right.}
\label{fig:leftmost-return}
\end{figure}

All sites in $I_j$ to the left of $i$ stay empty, so each flip at $i$ has amplitude $b_i$.
The number of these flips is even because $i$ starts and ends empty. For $1\le s\le k$, uniformly in $j$,
\[
 \frac{b_{i+s}}{h_s}
 \le\frac{\ee^{-\theta d_j+d_j^\gamma}}{1-\ee^{-1}}=o(1),\qquad
 b_{i+s}+J_s\le(1+\varepsilon)h_s .
\]
Bounding the occupation of $i$ by one, the amplitude at $i+s$ is at most
\[
 b_{i+s}+J_s+\sum_{v=1}^{s-1}J_{s-v}\sigma_{i+v}
 \le(1+\varepsilon)\left(h_s+\sum_{v=1}^{s-1}J_{s-v}\sigma_{i+v}\right).
\]
\Needspace{4\baselineskip}
Set $K_k=K_k(h)$ as in~\eqref{eq:root}, with $K_0=0$. The bound on the $k$ spins to the right
is independent of when $i$ flips. For each fixed sequence of $n$ flips on these spins,
choosing the positions of the $2\ell$ flips at $i$ gives the binomial factor in the following bound.
\begin{align*}
 B_{j,k}
 &\le\sum_{\ell\ge1}\sum_{n\ge0}
 \binom{2\ell+n}{2\ell}\frac{\beta^{2\ell+n}}{(2\ell+n)!}
 b_i^{2\ell}(1+\varepsilon)^n\langle0^k|K_k^n|0^k\rangle\\
 &=\left(\sum_{\ell\ge1}\frac{(\beta b_i)^{2\ell}}{(2\ell)!}\right)
 \left(\sum_{n\ge0}\frac{[(1+\varepsilon)\beta]^n}{n!}\langle0^k|K_k^n|0^k\rangle\right)\\
 &=\big[\cosh(\beta b_i)-1\big]U_k((1+\varepsilon)\beta)\\
 &\le C b_i^2\ee^{\lambda k}\le C'\ee^{-2\theta d_j+(\lambda-2)k}.
\end{align*}
Since $\lambda>2$, summing the geometric series in $k$ gives
\begin{align*}
 0\le B_j-1
 &\le C'\ee^{-2\theta d_j}\sum_{k=0}^{d_j-2}\ee^{(\lambda-2)k}
 \le C''\ee^{-[2(1+\theta)-\lambda]d_j}.\\
 \shortintertext{We use $\log B_j\le B_j-1$ and sum over $j$. Since the $d_j$ are distinct integers, extending the sum to all integers $d\ge d_1$ gives the upper bound}
 0\le\sum_{j=1}^m\log B_j
 &\le\sum_{j=1}^m(B_j-1)
 \le C''\sum_{d\ge d_1}\ee^{-[2(1+\theta)-\lambda]d}=o(1).
\end{align*}
Thus~\eqref{eq:pattern-product} gives
\[
 0\le\omega_V(Q_r\mid P_r)\le (1-\delta_{\beta,\gamma})^r\ee^{o(1)}
 \xrightarrow[r\to\infty]{}0 .
\]
Both bounds are uniform in $V$, so we may first take $V\uparrow\mathbb Z$ at fixed $r$.
\end{proof}

The proof leaves the limit at $T=T_\theta$ open. Define $T_*$ by $p_\gamma(1/T_*)=2$. For each $0<T<T_*$,
choose $\theta>0$ with $2(1+\theta)<p_\gamma(\beta)$ before taking $r\to\infty$.
Proposition~\ref{prop:pattern-thresholds}, Lemma~\ref{lem:equilibrium} and Section~\ref{sec:low-temperature-conclusion} give, for every $s\ge1$,
\[
 \omega(Q_r\mid P_r^{(\theta)})-\omega(Q_r)\longrightarrow1,\qquad
 \lambda_\beta(s)=2,\qquad \MC_\beta(s)=\infty .
\]
By Proposition~\ref{prop:properties}, $p_\gamma(t)\le h_1t$. Since $g_{a/2}\ge h_1$ for~\eqref{eq:H}, we obtain
\[
 T_{\rm low}=T_1<T_*=\lim_{\theta\downarrow0}T_\theta
 \le\frac{h_1}{2}<4d^2g_{a/2}\le T_{\rm high}.
\]
Thus any temperature above which LTQO holds must be at least $T_*>T_{\rm low}$.
\end{document}